\documentclass[11pt,a4paper]{article}
\usepackage{jheppub}
\usepackage{booktabs}
\newcommand{\lead}[1]{\par\smallskip\noindent\textit{#1}\enspace}
\newcommand{\arx}[1]{\href{https://arxiv.org/abs/#1}{arXiv:#1}}
\newcommand{\dd}{\mathrm d}
\let\originalcontents\tableofcontents
\renewcommand{\tableofcontents}{\begingroup\linespread{1.0}\fontsize{12}{15}\selectfont\originalcontents\endgroup}
\title{Can One Hear an Emergent Singularity\\ in Cold Holographic Matter?}
\author{Kazem Bitaghsir Fadafan}
\affiliation{Faculty of Physics, Shahrood University of Technology,\\
P.O. Box 3619995161, Shahrood, Iran}
\emailAdd{bitaghsir@shahroodut.ac.ir}
\hypersetup{pdfauthor={Kazem Bitaghsir Fadafan},pdftitle={Can One Hear an Emergent Singularity in Cold Holographic Matter?}}
\abstract{An electric field can create a horizon for flavour excitations in a holographic gauge theory at zero temperature. What can a boundary current reveal about the geometry behind it? For massless D3/D7 flavours we follow each transverse quasinormal pole as we add a small momentum along or across the field. The two frequency shifts obey different large-overtone laws. By continuing the wave from the boundary to the effective horizon, we trace both laws to the same interior singularity. Two examples illustrate the limits of this inference. On a neutral D3/D5 defect, heating and driving can produce identical retarded current correlators at every momentum, yet a weak pulse distinguishes the states through their nonlinear response. At finite density without a drive, two D7 operators probe the same complex radial root. In a deformation of the wave equation, changing the angular coupling can erase the leading angular logarithm while leaving the root and the singlet response unchanged. Which features of a singularity we can hear therefore depends on how the operator couples to the geometry.}

\begin{document}
\maketitle
\raggedbottom
\section{Introduction}
\label{intro}
An electric field can create a horizon for flavour excitations even when the adjoint sector is in its vacuum. In the probe limit the ambient spacetime remains anti-de Sitter, while the geometry governing the flavour current develops an interior of its own. The AdS/CFT correspondence~\cite{maldacena} relates the boundary value of a bulk gauge field to the source for this current and its radial flux to the response~\cite{gkp,witten}. We use this relation to ask two questions. \emph{Which singularity controls the current response? How much does that response tell us about the state?}

For a gravitational black hole, the analytically continued correlator can encode a travel time to the singularity even though no causal signal returns from behind the horizon~\cite{r15}. Related information appears in the thermal operator product expansion (OPE)~\cite{ope}, in exponentially small contributions to spectral functions~\cite{r16,r17,r18} and in defect correlators~\cite{line}. A particularly direct probe of local geometry follows the shift of a highly damped quasinormal mode with spatial momentum~\cite{hear}. Its interpretation requires identifying the endpoint reached by the wave. A branch point can obstruct the deformation of a complex trajectory to the real interior, a phenomenon known as a holographic veil~\cite{veil}.

\begin{figure}[!htb]\centering
\includegraphics[width=\linewidth]{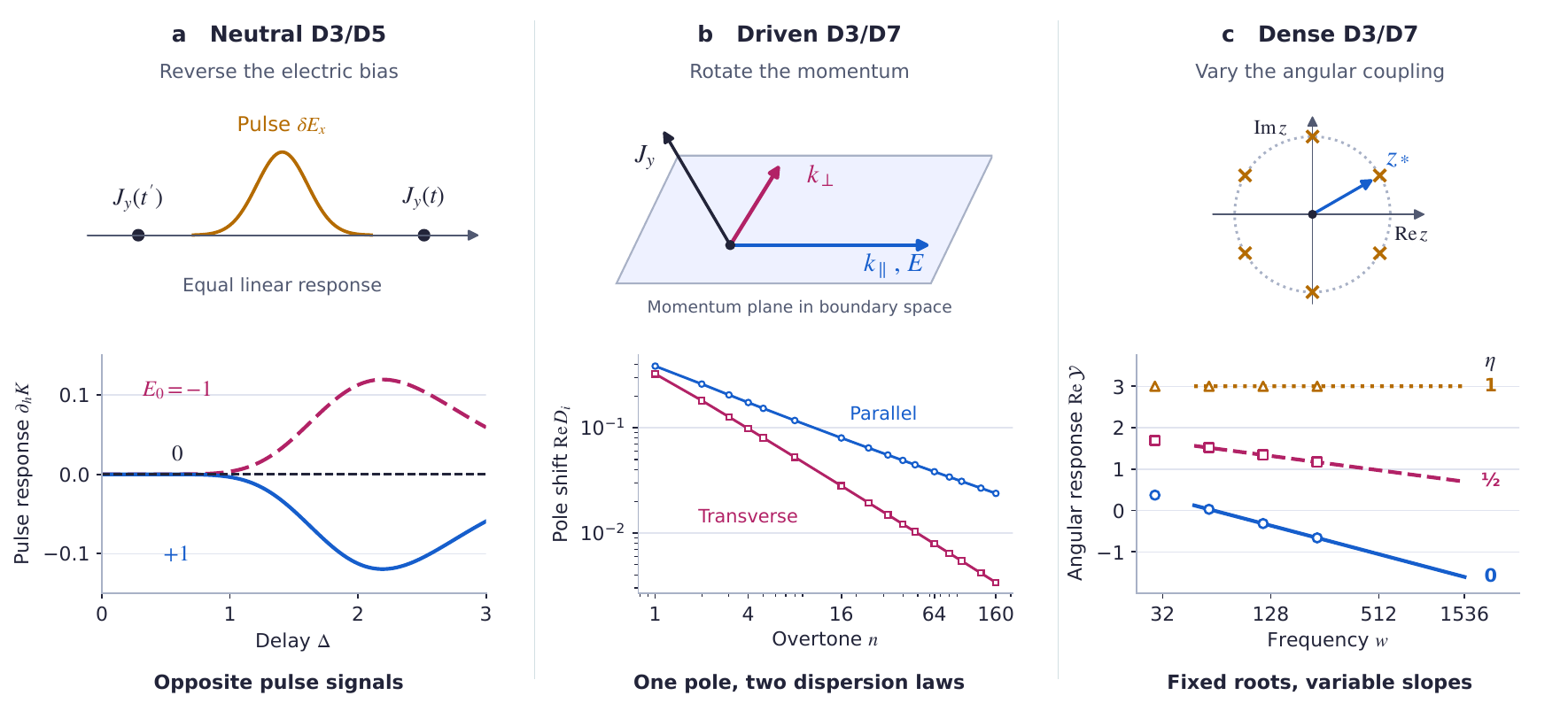}
\caption{Three probes of flavour response. (a) At $M=1$ the same weak longitudinal pulse produces opposite changes of the transverse kernel for opposite biases. The equilibrium response to the pulse vanishes at linear order in its height. (b) At fixed polarization the same pole moves by different amounts per unit squared momentum along and across the current. The shaded plane spans the boundary directions $x$ and $x_3$. (c) In a model deformation of the D7 wave equation, varying the angular weight leaves all six complex roots fixed. The leading angular logarithm disappears at $\eta=1$. Open symbols use the timelike spectrum and lines use the complex continuation.}\label{overview}
\end{figure}

Flavour probes~\cite{kk,defect,ko} allow us to separate the geometry seen by a current from that of the thermal bath. The open-string metric sets the characteristic speeds~\cite{osm,BKK}, while the kinetic weight also enters the scattering problem. A harmonic on the internal sphere also probes its radius. The D3/D7 system has been used to study finite-coupling corrections to the DC conductivity~\cite{AF}, Weyl semimetals and their extensions to effective Gauss--Bonnet geometries~\cite{WSM,GBWSM} and, with a phenomenological modification of the brane action, dense quark matter~\cite{FRE}. Here we ask which features of the current response can be attributed to the geometry once the couplings of the probe are taken into account. We address this question through three measurements (figure~\ref{overview}). Throughout we take massless equatorial embeddings and zero magnetic field.

Our principal result concerns the driven D3/D7 conductor in section~\ref{D7}. For a fixed transverse polarization, the derivative of the $n$th pole with respect to squared momentum falls as $n^{-1/2}$ along the field and as $(\log n)/n$ across it. We connect both laws to the real interior by constructing the continuation to the physical horizon and controlling the zero-momentum spectral determinant in a fixed strip of complex optical frequency. A separate exterior calculation tests the matched coefficients through $n=160$.

The other measurements delimit what this result tells us. We begin in section~\ref{D5} with the neutral D3/D5 defect, whose homogeneous transport and noise exhibit effective thermality~\cite{r9,r10,r11}. Although the mean current distinguishes driving from heating, the entire singlet retarded current tensor can agree in the two states. A pulse reveals the sign of the drive through a cubic coupling. In section~\ref{cold} we turn off the field and introduce a density on the D7. Comparing two operators separates the location of a complex root from the strength of its spectral signature. Here our prediction uses a single reflected wave. We test it against the timelike spectrum and large Euclidean orders and specify where competing reflections could enter.

\section{Flavour probes and emergent geometries}\label{general}

A transverse wave carries two kinds of information. Its travel time depends on the open-string metric, whereas its amplitude also depends on the radial kinetic weight. A singularity of the metric can therefore be difficult to detect in a particular channel. We first identify the combinations measured by the current.

The D3/D7 system is four-dimensional $\mathcal N=4$ $SU(N_c)$ super Yang--Mills theory coupled to $N_f$ fundamental $\mathcal N=2$ hypermultiplets~\cite{kk,ko,meson}. The vacuum theory with flavours preserves $\mathcal N=2$ supersymmetry. The adjoint hypermultiplet remains present, and no supersymmetry of the driven state is assumed.

For D3/D5 the same four-dimensional adjoint fields interact with fundamental hypermultiplets confined to a planar $2+1$ dimensional defect~\cite{defect}. The massless vacuum preserves three-dimensional $\mathcal N=4$ supersymmetry on the defect. In both systems we use the diagonal $U(1)$ of the flavour group, with fundamental charge normalized to one. A density is an expectation value of $J^t$. A drive is a boundary field strength $F_{tx}=-E$. A radial flux $F_{zt}$ can sustain the former with the latter exactly zero.

We take $N_c$ large, $N_f$ fixed and the 't Hooft coupling large in the classical probe regime. At zero mass the branes wrap $AdS_5\times S^3$ and $AdS_4\times S^2$ respectively in the vacuum. We set the common curvature radius to one, absorb $2\pi\alpha'$ in the gauge field, and use $e^{-i\omega t}$. The displacement $d$ in the brane normalization carries boundary mass dimension three for the D7. In either theory $E$ has dimension two. The dissipated power per unit flavour volume is $E\langle J_x\rangle$. The probe limit is taken before late times so that this flux need not heat the bath appreciably. Only the comparison experiment introduced in section~\ref{pulse} requires a bath at nonzero temperature.

Let $g$ be the induced metric and $F$ the background field strength. The symmetric part of $(g+F)^{-1}$ is the inverse of the open-string metric $G=g-Fg^{-1}F$. Table~\ref{notations} collects conventions.

The determinant in the Dirac--Born--Infeld (DBI) action supplies a separate measure~\cite{osm}. For the polarizations used here the separation follows from the block determinant derived below. After removing a stationary time--radius cross term let $X$ be optical distance, $dX/dz=\sqrt{G_{zz}/(-G_{tt})}$ outside the horizon. With a positive radial weight $P$ and an internal harmonic of eigenvalue $\lambda_\ell$, the Fourier mode obeys
\begin{align}
 (P a')'+P\Big[\omega^2-\sum_i k_i^2 C_i-\lambda_\ell U\Big]a&=0,
 &C_i=\frac{-G_{tt}}{G_{ii}},\quad U=\frac{-G_{tt}}{R^2} .\label{radial}
\end{align}
Primes here denote $X$ derivatives and $R$ is the internal radius. In the equation for $\psi=\sqrt P\,a$, the potential is $V+\sum_i k_i^2 C_i+\lambda_\ell U$ with $V=(\sqrt P)''/\sqrt P$. The retarded solution is ingoing in the infrared. Its boundary flux divided by the source defines the response, up to local counterterms. We compare separated times or use the same counterterms in the two states.

The two insertions have a simple interpretation. Momentum measures the squared coordinate speed $C_i$ at fixed radius, while a sphere harmonic supplies a redshifted mass. To see how the kinetic weight enters, isolate the $y$ direction of a transverse fluctuation on the equatorial brane. The background has no $y$ components. If $D$ denotes the remaining block of $g+F$, the Schur complement in the determinant is $g_{yy}+(\partial a_y)^T D^{-1}\partial a_y$. Only the symmetric inverse contributes. A unit-normalized harmonic on the unit three-sphere has integrated squared gradient $\ell(\ell+2)$. Expanding the square root and changing to optical distance gives the common radial and time weight

\begin{equation}
 P=\mathcal N\sqrt{-\det(g+F)}\,g^{yy}
       \sqrt{G^{zz}(-G^{tt})},
\end{equation}
with the determinant evaluated in the original radial variable after diagonalizing time. The time shift is chosen to vanish at the boundary. The radial canonical momentum then supplies the usual optical flux. In ingoing coordinates the off-diagonal term must be retained, as in section~\ref{pulse}.

Near an interior endpoint let the scale factors of the continued time coordinate and direction $i$ behave as $\tau^{p_t}$ and $\tau^{p_i}$ in remaining proper time. For $p_t<1$, optical distance $s$ from the endpoint behaves as $\tau^{1-p_t}$. Momentum enters the wave equation through the ratio of metric coefficients. Thus
\begin{equation}
 |G_{tt}/G_{ii}|\sim |s|^{-\gamma_i},\quad
 \gamma_i=\frac{2(p_i-p_t)}{1-p_t},\qquad
 \alpha_i=2-\gamma_i=\frac{2(1-p_i)}{1-p_t}.
\end{equation}
In the variable $\omega s$ the dimensionless perturbation is of order $k_i^2\omega^{-\alpha_i}$. A simple pole produces a logarithm when integrated between scales $1/|\omega|$ and one. For stronger poles the local connection can dominate. Vanishing connection coefficients, extra singularities and regular outer terms must be checked channel by channel. This is the link with the overtone diagnostic of Ref.~\cite{hear}. The driven D7 directly tests overtone dispersion. The other experiments use different observables.
\begin{table}[p]\centering\small
\renewcommand{\arraystretch}{1.12}
\begin{tabular}{@{}p{.252\linewidth}@{\hspace{.025\linewidth}}p{.722\linewidth}@{}}
\toprule
Symbols & Meaning\\\midrule
\multicolumn{2}{@{}l}{\textit{Common conventions}}\\[2pt]
$g_{ab},G_{ab}$ & Induced metric and open-string metric.\\
$A,B,R$ & Optical metric factors $-G_{tt},G_{xx}$ and internal radius.\\
$Z_{\rm eff},P,V$ & Reduced coupling, kinetic weight and potential $\mbox{$V=(\sqrt P)''/\sqrt P$}$ in optical distance $X$.\\
$C_i,U,\lambda_\ell$ & Squared speed $-G_{tt}/G_{ii}$, angular weight $-G_{tt}/R^2$ and harmonic eigenvalue $\ell(\ell+2)$ on the unit $S^3$.\\
$\tau,p_t,p_i$ & Remaining proper time and powers of the scale factors.\\
$\gamma_i,\alpha_i$ & Singular power of $C_i$ and momentum exponent $2-\gamma_i$.\\
\midrule
\multicolumn{2}{@{}l}{\textit{Neutral D3/D5 defect (section~\ref{D5})}}\\[2pt]
$T,E_0,\sigma$ & Bath temperature, signed electric bias and conductivity.\\
$M,T_*$ & Scale $M=(\pi T)^4+E_0^2$ and temperature $T_*=M^{1/4}/\pi$.\\
$u,w,q$ & Cold driven variables $\sqrt E\,z,\omega/\sqrt E,k/\sqrt E$ for $E>0$.\\
$s,F(s),s_*$ & Optical coordinate, profile $1-u(s)^4$ and endpoint $\pi(1+i)/4$.\\
$\Delta,\Delta_*$ & Delay $t-t'$ and complex branch time $2s_*/M^{1/4}$.\\
$Z(s;t),K$ & Outgoing radial ray at time $s$ and normalized momentum derivative of the retarded response.\\
$\mathcal R,\mathcal R_{\rm int}$ & Pulse susceptibility $\delta K/\delta E(v_p)$ and its integral over $t'<v_p<t$.\\
\midrule
\multicolumn{2}{@{}l}{\textit{Driven D3/D7 conductor (section~\ref{D7})}}\\[2pt]
$u,f,g,H_E$ & Radius $\sqrt E\,z$, functions $1-u^4$, $1-u^6$ and product $fg$.\\
$X_*,\Gamma_1,\Gamma_2$ & Continued optical endpoint and paths from the boundary to the endpoint and onwards to the horizon.\\
$\mathcal Z,\mathcal D$ & Optical frequency $\omega X_*$ and normalized spectral determinant.\\
$\omega_n,D_i,T_i$ & Pole of overtone $n$, derivative $\partial_{k_i^2}\omega_n|_{\mathbf k=0}$ and rescaled shift $2X_*\omega_nD_i$, with $i=\parallel,\perp$ relative to the field.\\
\midrule
\multicolumn{2}{@{}l}{\textit{D3/D7 at finite density (section~\ref{cold})}}\\[2pt]
$d,H_d,z_m,z_*$ & Density, radial function $1+z^6$ in density units, its six roots and the representative root $z_*=e^{i\pi/6}$.\\
$Q,w,b,q$ & Euclidean scale $\sqrt{\Omega^2+k^2}$, timelike scale $\sqrt{\omega^2-k^2}$, momentum variable $k^2/Q^2$ and complex scale $Qz_*$.\\
$J_\ell,\delta_\ell$ & Normalized jump and spectral ratio $\rho_\ell/\rho_\ell^{\rm vac}-1$.\\
$\mathcal X,\mathcal Y$ & Momentum and angular diagnostics of the jump. Hats denote estimates from the timelike spectrum.\\
$j,x_j,y_j$ & Euclidean order and normalized coefficient ratios.\\
$\eta,\mathcal A$ & Angular deformation and connection coefficient $\pi^2/192$.\\
\bottomrule
\end{tabular}
\caption{Notation by measurement. Energy units are $\sqrt E$ for cold driving and $d^{1/3}$ at finite density.}\label{notations}
\end{table}
\clearpage
\lead{What can a current correlator determine?}
We distinguish the \emph{real interior endpoint} reached beyond a probe horizon from a \emph{branch point in complex time} of a continued boundary response. The latter can encode a round trip to the former. A \emph{complex radial root} is a singular point of the analytically continued wave equation away from the real radial axis. At finite density such a point controls a damped oscillation even though the real infrared end is infinitely far away in optical distance.

For a five-dimensional Maxwell action of weight $Z_{\rm eff}$ in optical gauge $A(-dt^2+dz^2)+B\,d\mathbf x^2$, the transverse kinetic weight is $P=Z_{\rm eff}\sqrt B$ and the speed squared is $C=A/B$. The volume of a wrapped sphere is included in $Z_{\rm eff}$. With a common higher-dimensional Maxwell coupling the angular term is $\lambda A/R^2$. The transformation
\begin{equation}
 (A,B,Z_{\rm eff},R^2)\longmapsto(fA,fB,Z_{\rm eff}/\sqrt f,fR^2)
\end{equation}
preserves all three combinations whenever $f$ is smooth, positive and tends to one at the boundary. With the same radial domain, boundary conditions and counterterms, the normalized solution and its flux coincide. In the four noncompact D5 dimensions the conformal factors from the Maxwell measure and the two inverse metrics cancel even at fixed coupling.

Two correlators can resolve an inverse problem when the bulk equations are sufficiently constrained~\cite{fan}. Here a second operator in the same tower measures $U$, provided its source is calibrated independently. Every higher harmonic measures a multiple of the same ratio $A/R^2$. Knowing the ultraviolet dimension fixes only the boundary radius. A choice of embedding and microscopic action supplies additional information about the interior. An arbitrary rescaling need not solve those equations, and a rescaling singular at a continued endpoint can change its proper-distance powers. We quote those powers in the conventional DBI frame.

\section{Effective thermality and its limitations}\label{D5}
In the classical probe limit, consider the massless, equatorial D3/D5 defect at zero charge density, with no internal flux or magnetic field. For the singlet current the stationary bias $E_0$ and bath temperature $T$ enter only through $M=(\pi T)^4+E_0^2$. At every frequency and momentum the retarded tensor satisfies
\begin{equation}
 G_R^{\mu\nu}(\omega,\mathbf k;T,E_0)
 =G_R^{\mu\nu}(\omega,\mathbf k;M^{1/4}/\pi,0),\qquad \mu,\nu=t,x,y .
 \label{res1}
\end{equation}
The mean current and dissipated power distinguish these preparations immediately. We ask whether fluctuations alone suffice. We first locate the signature of the interior in the cold driven defect, then prove why heating can reproduce it.

\subsection{Heating and driving on the D3/D5 defect}\label{pulse}
Take $A_x=-Et+h(z)$, $E>0$, $d=0$. The defect lives in $2+1$ dimensions. Integrating out the wrapped $S^2$ gives the DBI density and conserved current in tension units,
\[
 {\cal L}\propto-z^{-4}\sqrt{1-E^2z^4+z^4h'^2},
 \qquad h'^2=j^2\frac{1-E^2z^4}{1-j^2z^4}.
\]
Reality through the first zero fixes $j=E$ on the dissipative branch. The regular solution has $h'=E$. With $f=1-E^2z^4$ the horizon lies at $z_h=1/\sqrt E$ and its temperature is $T_*=|f'(z_h)|/(4\pi)=\sqrt E/\pi$. After shifting time, the nonzero open-string metric components are~\cite{BKK,r9,r10,r11}
\begin{equation}
 G_{tt}=-f/z^2,\quad G_{zz}=1/(z^2 f),\quad
 G_{xx}=G_{yy}=z^{-2},\quad G_{ab}=\gamma^{(2)}_{ab}.
\end{equation}
Here $\gamma^{(p)}$ denotes the metric of the unit $p$-sphere. The optical weight for this transverse wave is constant.
Set $u=\sqrt E z$, $w=\omega/\sqrt E$, $q=k/\sqrt E$. The curvature invariant of the four-dimensional part of the open-string metric $R_{abcd}R^{abcd}=24+56u^8$ diverges as $u\to\infty$. With remaining proper time $\tau\simeq1/(2u^2)$ the scale factors have powers $(-1/2,1/2,1/2)$ along $(t,x,y)$, all spacelike inside the horizon.

A homogeneous wave feels no radial variation of its kinetic weight. Giving it momentum introduces the local propagation speed, which varies from the boundary to the horizon.

For a transverse $a_y e^{ikx-i\omega t}$, use $s=\int_0^u dv/(1-v^4)=(\operatorname{arctanh}u+\arctan u)/2$. The quadratic DBI equation reduces to
\[
 -a_{ss}+q^2F(s)a=w^2a,\qquad F(s)=1-u(s)^4 .
\]
As in Refs.~\cite{r9,r10}, at $q=0$ the solution $a=e^{iws}$ is ingoing. It yields $G_R=-i\sigma\omega$ with no homogeneous pole tower. For $\Xi=a_s/a=iw+q^2\Xi_1+\cdots$, the equation $\Xi_1'+2iw\Xi_1=F$ and ingoing regularity give $\Xi_1(0)=-I(w)$. Hence
\[
 G_R=-i\sigma\omega+\frac{\sigma k^2}{\sqrt E}I(w)+O(k^4),\qquad
 I(w)=\int_0^\infty F(s)e^{2iws}ds=\int_0^1e^{2iws(u)}du .
\]
The homogeneous noise measures $T_*=1/\beta_*$~\cite{r10}. Spatial resolution gives considerably more information. Inverting the Fourier transform sets $2s=\sqrt E\,t$, so at positive times, away from contact terms,

\begin{equation}
 F(s)=\frac{2}{\sigma}\left.\partial_{k^2}G_R(2s/\sqrt E,k)\right|_{k=0},
 \qquad u(s)=\int_0^s F(v)\,dv,\qquad s>0.
\end{equation}
This reconstruction uses the specific relation $du/ds=F$ in the D5 solution. The normalization can be calibrated by the homogeneous conductivity. In the stated radial gauge the exterior blackening function follows parametrically. The continuation to $s_*$ requires analyticity and a choice of sheet. Recovering a branch from noisy real-time data is a separate problem.

Continuing past the horizon pole on the upper sheet gives $s_*=\pi(1+i)/4$ at $u=\infty$. Since $s-s_*\sim1/(3u^3)$, the speed profile has a branch $F\sim-[3(s-s_*)]^{-4/3}$. Its location in time is the continued round trip $2s_*/\sqrt E=(1+i)/(2T_*)$~\cite{r15,r16,r17,r18}. The corresponding oscillation in $\mathrm{Re}\,I$ is exponentially damped. Here the momentum derivative at zero momentum precedes the large-frequency limit.

To compare preparations, allow a nonzero bath temperature $T$. In ingoing coordinates the induced metric along $(v,z,x,y)$ and the electric field are

\begin{equation}
 g_4=z^{-2}[-f_T\,dv^2-2\,dv\,dz+dx^2+dy^2],\quad
 f_T=1-(\pi T)^4z^4,\qquad F=-E(v)\,dv\wedge dx .
\end{equation}
At $z=0$, $v$ equals boundary time. Both electromagnetic invariants vanish, so the DBI determinant is unchanged and the homogeneous current is $J_x=\sigma E(v)$~\cite{r9}. The driven defect dissipates power $\sigma E_0^2$ per unit area. We neglect heating of the adjoint bath in the probe limit.

Earlier work related the homogeneous noise to an effective temperature~\cite{r10,r11}. For related conductivity and higher-point calculations see Refs.~\cite{ac,chaos}. To test the entire tensor we retain the radial constraint.

Let $a_m$ be an internal singlet, $m=v,z,x,y$, and write $b_{mn}=\partial_m a_n-\partial_n a_m$. After integration over the two-sphere the DBI action to quadratic order is
\begin{align}
 S_2&=-\frac{\sigma}{2}\int dv\,dz\,d^2x\,\bigg[
 -b_{vz}^2+b_{xy}^2+\sum_{i=x,y}\big(f b_{zi}^2-2 b_{vi}b_{zi}\big)\bigg],
 \label{tensoraction}\\
 f(v,z)&=1-M(v)z^4,\qquad M(v)=(\pi T)^4+E(v)^2 .
\end{align}

The open-string metric in the same ingoing chart has
\begin{equation}
 G_{vv}=-f/z^2,\quad G_{vz}=G_{zv}=-z^{-2},\quad G_{zz}=0,\quad
 G_{xx}=G_{yy}=z^{-2},\quad G_{ab}=\gamma^{(2)}_{ab}.
\end{equation}
The inverse block has $G^{vv}=0$, $G^{vz}=G^{zv}=-z^2$ and $G^{zz}=z^2 f$.

At constant $M$, setting $dv=dt-dz/f$ gives $G_{tt}=-f/z^2$ and $G_{zz}=1/(z^2 f)$ with $f=1-Mz^4$.

The null field leaves the measure $\sqrt{-\det(g_4+\bar F)}=z^{-4}$ unchanged. At the equator the singlet gauge fluctuation decouples from embedding scalars. The determinant expansion gives the same radial coefficient for both polarizations at quadratic order, whereas the cubic vertex retains a factor of the signed field (appendix~\ref{pumpextra}).

For a fluctuation parallel to the drive, the term linear in $b_{zx}$ inside the determinant must be squared when expanding its square root. This gives exactly the same correction to $b_{zx}^2$ as the transverse field receives in $b_{zy}^2$. The preferred direction of the one-point current drops out. The result is Maxwell theory with constant weight on the four-dimensional metric obtained by replacing $f_T$ by $f$. In particular its radial constraint is
\begin{equation}
 -\partial_v b_{vz}+\partial_i(b_{vi}-f b_{zi})=0 .
\end{equation}
The radial constraint fixes the same longitudinal Ward identity in both preparations. At fixed $M$ the canonical momenta, unit sources and future ingoing condition also coincide. This proves Eq.~\eqref{res1} in a common counterterm scheme, including the density and longitudinal channels. The tensor can depend on direction relative to $\mathbf k$, but it retains no further dependence on the orientation of the drive. Its continuation on a common sheet has the same complex-time branch in both states.

These conditions are restrictive. For a generic massive embedding a varying sphere volume gives a radial weight $W(z)$, and the null ansatz would require $\partial_z[W(z)E(v)]=0$. Internal flux also couples to the embedding through the Wess--Zumino term~\cite{flux}. We restrict the equality to the neutral, fluxless defect with no magnetic field and make no claim for scalar correlators. Section~\ref{D7} shows how even a massless embedding loses the degeneracy when the number of noncompact dimensions changes.

\subsection{Distinguishing the states through nonlinear response}\label{pumpsec}
The linear kernel depends on the square of the bias. A small change at fixed bath temperature varies this square by $2E_0\delta E$, retaining the sign relative to the pulse. Charge conjugation makes a three-current response vanish in any invariant neutral equilibrium state. It also requires the response to be odd under reversal of the bias. The DBI calculation fixes the magnitude and the sign for a specified pulse.

For a uniform pump $\delta F_{vx}=-\delta E(v)$ and two transverse legs $a=\delta A_y(v,z,x)$, the cubic vertex of appendix~\ref{pumpextra} reduces to the variation

\begin{equation}
 \delta S_2=\sigma\int dv\,dz\,dx\,dy\, z^4 E(v)\delta E(v)(\partial_z a)^2 .
\label{mixvertex}
\end{equation}
At zero background field the entire cubic gauge vertex vanishes. For the driven state the radial derivative in Eq.~\eqref{mixvertex} makes spatial resolution essential. Hereafter $a_v,a_z$ in the scalar equation denote derivatives. At $k=0$ the ingoing wave is independent of $z$ in these coordinates. To see how the coupling first becomes observable, prescribe a boundary source $a_0(v)$ and write $a=a_0+k^2 b+O(k^4)$ in momentum space. The field equation and the first correction $p=\partial_z b$ satisfy
\begin{equation}
 \partial_z(fa_z)-2a_{vz}-k^2 a=0,\qquad
 (\partial_v-\tfrac12 f\partial_z)p=\tfrac12 f_z p-\tfrac12 a_0 .
\end{equation}
For an impulse at $t'$ the jump is $p(t'^+,z)=-1/2$. The boundary response in our convention is $\sigma(a_v-fa_z)|_{z=0}$. Let $Z(s;t)$ be the outgoing ray reaching the boundary at $t$, with $\partial_s Z=-f(s,Z)/2$, $Z(t;t)=0$. Transport along it yields, for $t>t'$,
\begin{equation}
 K(t,t')\equiv\frac{2}{\sigma}\left.\partial_{k^2}G_R^{yy}(t,t';k)\right|_0
 =\exp\left[-2\int_{t'}^t M(s)Z(s;t)^3\,ds\right].\label{kernel}
\end{equation}
Equation~\eqref{kernel} holds for bounded piecewise smooth pumps on finite intervals where the terminal ray remains finite and the incoming state is unperturbed before the source. A moving zero of $f$ need not be an event horizon. In a stationary state write $Z_s=Z(s;t)$ and $f_s=1-MZ_s^4$. Then $K=f_{t'}$, in agreement with the Fourier inversion.

Perturb the bias by $E(v)=E_0+h\,g(v)$ at fixed $T$. For a pulse inserted at time $v_p$, we take $M>0$, finite $t'<v_p<t$ and the stationary exterior branch $0<Z_{v_p}<Z_{t'}<M^{-1/4}$. The terminal condition fixes the variation of the ray,
\begin{equation}
 \frac{\delta Z(s;t)}{\delta E(v_p)}
 =-E_0 Z_{v_p}^4\frac{f_s}{f_{v_p}}\,\theta(v_p-s),\qquad t'\leq s<t.
\end{equation}
Indeed the homogeneous variational equation transports a displacement by $f_s/f_{v_p}$. Substitution into Eq.~\eqref{kernel}, including the explicit variation of $M$, gives
\begin{equation}
 \mathcal R(t,v_p,t')=\frac{\delta K(t,t')}{\delta E(v_p)}
 =-4 E_0 K\,Z_{v_p}^3\frac{1-M Z_{v_p} Z_{t'}^3}{1-M Z_{v_p}^4}.\label{pulseR}
\end{equation}
For $t'<v_p<t$ one has $0<M^{1/4}Z_{v_p}<M^{1/4}Z_{t'}<1$. Thus $0<(1-MZ_{v_p} Z_{t'}^3)/(1-MZ_{v_p}^4)<1$. The response has the opposite sign to $E_0$, with the sign defined relative to the calibrated pump direction.

For $t'<v_p<t$ the causal three-current response contains the nested commutator $(-i)^2\langle[[J_y(t),J_x(v_p)],J_y(t')]\rangle$ in the driven state~\cite{sk}. The pump carries zero momentum and the probes carry opposite momenta. Varying the vector source gives $\partial_{v_p}\mathcal R$ by integration by parts, since $\delta E=-\partial_{v_p}\delta A_{r,x}$. This relation assumes support strictly between the insertions. Appendix~\ref{pumpextra} checks the sign independently.

For a uniform bias change throughout the interval, $K=F(M^{1/4}\Delta/2)$ with $\Delta=t-t'$. Consequently
\begin{equation}
 \int_{t'}^t\mathcal R\,\dd v_p=\left.\partial_{E_0}K\right|_T
 =\frac{E_0\Delta}{2M}\partial_\Delta K
 =-\frac{E_0\Delta^4}{8}+O(E_0 M\Delta^8).
\label{res2}\end{equation}

A rectangular pulse of height $h$ thus changes $K$ by $-hE_0\Delta^4/8$ to leading order at short delay.

On the same continued sheet $K\sim C(\Delta-\Delta_*)^{-4/3}$, where $\Delta_*=\pi(1+i)/(2M^{1/4})$. The bias derivative has leading term $-2E_0\Delta_* C(\Delta-\Delta_*)^{-7/3}/(3M)$ for $E_0\ne0$. The extra power comes from the motion of the branch point as the state changes. It carries no additional curvature exponent. The real-time pulse test does not require this continuation.

\begin{figure}[!htb]\centering\includegraphics[width=.94\linewidth]{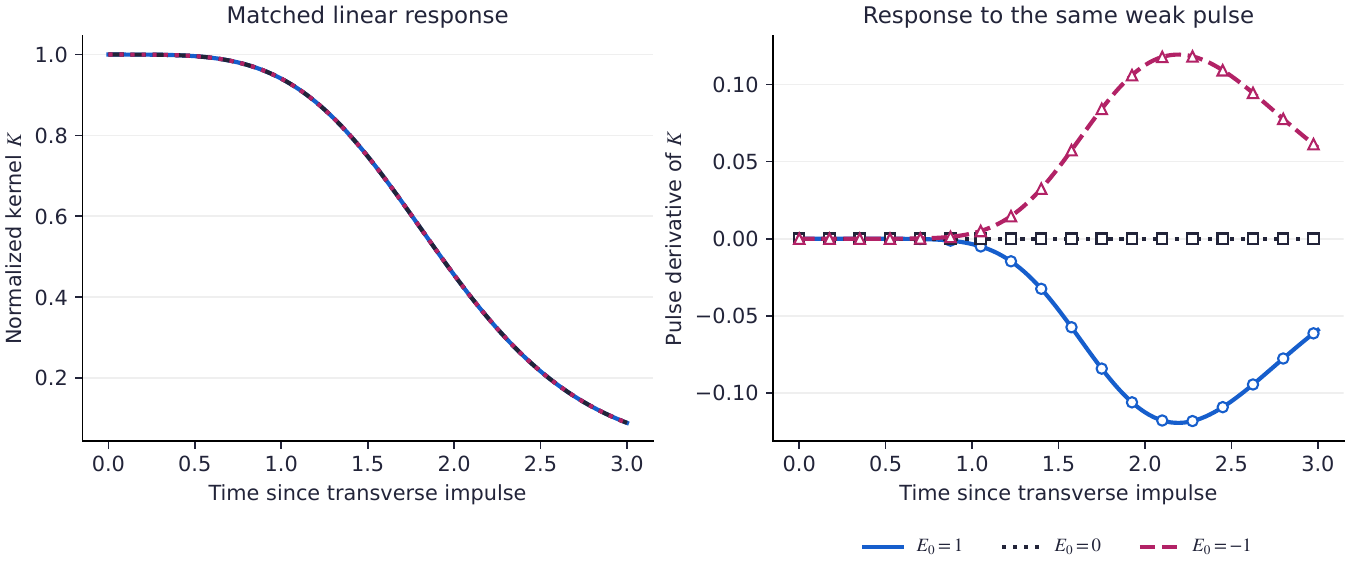}
\caption{At $M=1$ the three linear kernels coincide (left). A Gaussian pulse reverses its effect on the transverse kernel when the bias is reversed and gives no first-order signal in equilibrium (right). Lines show Eq.~\eqref{pulseR} and open symbols show independent radial evolution.}\label{pulsetest}\end{figure}

Figure~\ref{pulsetest} compares the pulse formula with independent radial evolution. One could divide the integrated response by the time derivative in Eq.~\eqref{res2}, but numerical differentiation amplifies noise. For stationary data define $Z=Z(t';t)$ and $\mathcal R_{\rm int}=\int_{t'}^t\mathcal R\,\dd v_p$. The ray starts at $Z(0)=0$ as a function of delay and satisfies $dZ/d\Delta=K/2$. Eliminating the derivative and the unknown effective scale gives
\begin{equation}
 Z=\frac12\int_0^\Delta K(s)\,ds,\qquad
 M=\frac{1-K}{Z^4},\qquad
 E_0=-\frac{\mathcal R_{\rm int}}{\Delta Z^3 K},\qquad
 \pi T=(M-E_0^2)^{1/4} .\label{recover}
\end{equation}
Equation~\eqref{recover} assumes a calibrated $\sigma$, a stationary exterior with $M>0$ and $0<Z_{v_p}<Z_{t'}<M^{-1/4}$ for $t'<v_p<t$. The susceptibility is measured with weak, bounded, piecewise smooth perturbations confined to this finite interval at fixed bath temperature. The reconstruction needs spatial resolution of the $k^2$ coefficient, but requires no measurement of the mean current.

The response is weak at both short and long delays. For a uniform bias shift, set $x=M^{1/4}Z$ and $\delta=M^{1/4}\Delta=\arctan x+\operatorname{arctanh}x$. At fixed $M$, the magnitude of the integrated response per unit $|E_0|$ is proportional to $\delta x^3(1-x^4)$. Its maximum satisfies $2x+\delta(3-7x^4)=0$, giving $\delta\simeq2.011$ for constant absolute uncertainty in the signal. The two preparations thus have identical linear branch points even though a finite-delay measurement of the nonlinear response separates them.

\section{Hearing the interior of a driven D3/D7 conductor}\label{D7}
On the driven D7 the directional dependence survives already in linear response. Follow a single pole of the transverse current as its momentum is increased from zero. For large overtone number $n$, its shift per unit squared momentum falls as $n^{-1/2}$ along the current and as $(\log n)/n$ across it. Both shifts probe the same singularity behind the effective horizon. To identify it we must follow the wave all the way from the boundary to the physical horizon.

Why should adding one spatial direction matter? For a massless brane with $D$ noncompact dimensions the Maxwell density carries a factor $z^{4-D}$. The ingoing field $F=-E(v)dv\wedge dx$ leaves the DBI determinant unchanged, yet its equation requires $\partial_z[z^{4-D}E(v)]=0$. With constant tension and wrapped volume this holds on the D5 and fails at nonzero drive on the D7. The stationary D7 solution consequently contains a radial field that singles out the current direction.

\subsection{The emergent horizon and its anisotropic interior}
Take a massless D7 probe in Poincar\'e AdS, with a constant field $E>0$ along $x$. The ansatz $A_x=-Et+h(z)$ drives a current with zero net charge density. In the probe limit the bath absorbs the dissipated power. This state differs from the static finite-density configuration with $A_t(z)$ and no applied field. For the electric response and its effective temperature see Refs.~\cite{HO,HN}. Related studies of stability and meson dissociation include Refs.~\cite{inst,IKM}.

The radial DBI density is proportional to $-z^{-5}\sqrt{1-E^2z^4+z^4 h'^2}$. The conserved current in DBI units satisfies
\begin{equation}
 h'^2=j^2 z^2\frac{1-E^2 z^4}{1-j^2z^6}.
\end{equation}
Simultaneous sign changes fix $j^2=E^3$ on the regular conducting branch. Put $u=\sqrt E\, z$, and measure frequency and momentum in units of $\sqrt E$. Set $f=1-u^4$, $g=1-u^6$ and ${H_E}=fg$. After a radial shift of time the open-string metric in the conventional frame of Ref.~\cite[Eq.~3.38]{BKK} has components

\begin{equation}
 G_{tt}=-\frac f{u^2},\quad G_{uu}=\frac1{u^2g},\quad
 G_{xx}=\frac f{u^2g},\quad G_{yy}=G_{33}=\frac1{u^2},\quad
 G_{ab}=\gamma^{(3)}_{ab}.
\end{equation}
Thus $C_\parallel=g$ and $C_\perp=f$. The factor $\sqrt{f/g}$ in the DBI measure $u^{-5}\sqrt{f/g}$ cancels in the optical weight, leaving $P\propto1/u$.
The common zero at $u=1$ is a regular future horizon with $T_{\rm eff}=\sqrt{6E}/(2\pi)$ in physical units. The closed-string bath has no thermal horizon.

Choose $\delta A_y=a(u)e^{-i\omega t+ik_\parallel x+ik_\perp x_3}$, independent of the internal sphere. In both tests the polarization is orthogonal to the applied field and momentum. Expanding the determinant in the $y$ row and column leaves the symmetric inverse of $g_{\rm ind}+F$ in the derivative bilinear. The measure includes $\sqrt{f/g}$. The Wess--Zumino term gives no internal two-form in this channel. Hence
\begin{equation}
 \partial_u\left(\frac{\sqrt {H_E}}{u}\partial_u a\right)+
 \frac{\omega^2-k_\parallel^2 g-k_\perp^2 f}{u\sqrt {H_E}}\,a=0 .
 \label{ewave}
\end{equation}
With $\dd X/\dd u=1/\sqrt {H_E}$ and $\psi=a/\sqrt u$, this becomes
\begin{align}
 -\psi_{XX}+(V+k_\parallel^2g+k_\perp^2f)\psi&=\omega^2\psi,\nonumber\\
 V=\frac{3{H_E}}{4u^2}-\frac{{H_E}'}{4u}
 &=\frac{3}{4u^2}+\frac{u^2}{4}+\frac{3u^4}{4}-\frac{7u^8}{4}.
 \label{pot}
\end{align}
Here the prime denotes $\partial_u$. The two protocols differ only in the insertion multiplying momentum squared.

The possibility of filamentary instability~\cite{inst} makes it important to check this channel. A growing ingoing mode would behave as $(1-u)^{-i\omega/\sqrt{24}}$ with $\mathrm{Im}\,\omega>0$, and normalizability requires $a=O(u^2)$ at the boundary. Both surface terms then vanish on integrating Eq.~\eqref{ewave} against $a^*$. The derivative term has positive weight $\sqrt {H_E}/u$, the momentum term is nonnegative, and the norm with weight $1/(u\sqrt {H_E})$ is finite. Thus $\omega^2$ must be positive real, excluding a growing mode. This argument is specific to the transverse sector.

At a simple zero $u_c$ of ${H_E}$, $u-u_c={H_E}'(u_c)(X-X_c)^2/4+\cdots$. All three functions $V,f,g$ are analytic in $X$ there. This includes the four unmatched zeros of $g$, even though $G_{xx}$ diverges there, and both unmatched zeros of $f$. It rules out a local singular scattering term at those points for $a_y$. The global sheet structure can still matter. The common roots $u=\pm1$ are logarithmic in $X$ and require a different treatment.

Beyond $u=1$ the coordinate $u$ is timelike. At $u\to\infty$ the remaining proper time is $\tau\simeq 1/(3u^3)$. Up to constant rescalings the metric becomes
\begin{equation}
 \dd s^2\simeq-\dd\tau^2+\tau^{-2/3}\dd t^2+
 \tau^{4/3}\dd x^2+\tau^{2/3}(\dd y^2+\dd x_3^2)+\dd\Omega_3^2 .
\end{equation}
The four powers are $(-1/3,2/3,1/3,1/3)$. Their sum is one and their squared sum is $7/9$. The Ricci scalar behaves as $-2/(9\tau^2)$. We refer to this anisotropic proper-time scaling as Kasner-like. The exponents describe the open-string metric in the DBI frame. Their squared sum differs from the vacuum Kasner value of unity. Applying $\alpha_i=2(1-p_i)/(1-p_t)$~\cite{hear} predicts $\alpha_\parallel=1/2$ and $\alpha_\perp=1$. We now test whether the wave actually reaches this region.

\subsection{Which singularity controls the resonances?}\label{stripsec}
Which singularity a wave encounters depends on the boundary conditions and on the sheet of the continued solution. A simple zero of ${H_E}$ can change the sheet of the optical coordinate even though the wave is regular there. We therefore ask two questions in succession. Can the incoming anti-Stokes line be moved onto the real radial path without meeting a holographic veil~\cite{veil}? Does the solution on this contour reproduce the ingoing boundary condition and the leading spectral determinant?
Continue $\sqrt {H_E}=(1-u^2)\sqrt{(1+u^2)(1+u^2+u^4)}$ from the boundary, passing above $u=1$. The pole contributes $i\pi/\sqrt{24}$. Inverting $u$ in the interior piece gives the endpoint
\begin{align}
 X_*&=\int_0^1\frac{1+u+u^2}{(1+u)\sqrt{(1+u^2)(1+u^2+u^4)}}\dd u
 +\frac{i\pi}{\sqrt{24}}\nonumber\\
 &=0.871898954+0.641274915i .
\end{align}
For $s=X-X_*$ one has $s\simeq1/(4u^4)$ on the positive interior branch. The singular terms of Eq.~\eqref{pot} are
\begin{equation}
 V\sim-\frac{7}{64s^2},\qquad
 g\sim-\frac{1}{8s^{3/2}},\qquad f\sim-\frac{1}{4s}.
 \label{insert}
\end{equation}
The optical distance $X_*$ sets the phase accumulated on a one-way trip to the endpoint. A high-frequency wave resolves a neighbourhood $|X-X_*|\sim1/|\omega|$ in which the inverse-square potential competes with $\omega^2$. The momentum terms there have different strengths. They affect the observed poles only if the continued horizon wave passes through this neighbourhood on the relevant sheet.

Put $\phi=\arg X_*$. For frequencies with limiting phase $-\phi$, an anti-Stokes line has constant $\operatorname{Im}(e^{-i\phi}X)$. The line from the boundary is
\begin{equation}
 \Gamma_1:\quad X=tX_*,\quad 0<t<1.
\end{equation}
Its lift stays in $0<\arg u<\pi/4$. The nearest nonreal root above the positive axis has argument $\pi/3$. The lift can therefore be deformed to the positive real contour passing above the horizon. The two paths reach the same endpoint, with $X-X_*\sim 1/(4u^4)$. Appendix~\ref{connection} establishes the sector bound. Regularity of $V$ at an isolated simple root would not suffice to establish it.

\begin{figure}[!htb]\centering
\includegraphics[width=.99\linewidth]{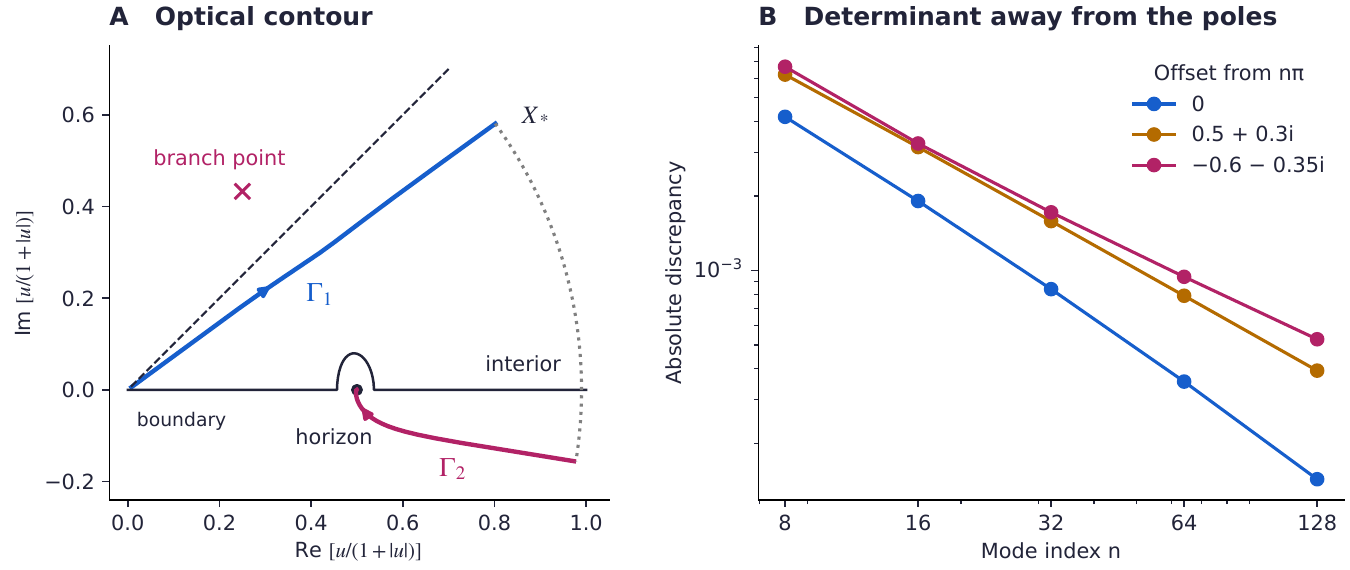}
\caption{The driven D7 at zero momentum. Left, the incoming and outgoing paths in the plane $u/(1+|u|)$. Arrows follow the wave from the boundary through $X_*$ at $|u|=\infty$ towards the horizon. The dotted arc indicates the bypass at large radius. The dashed ray bounds the incoming sector. The solid dark line shows the real contour with its horizon detour. Right, absolute difference between the integrated determinant and the leading term of Eq.~\eqref{stripdet} at three fixed offsets ${\mathcal Z}-n\pi$. The frequencies are chosen independently of the computed poles.}\label{figpath}
\end{figure}

At infinity use $v=1/u$. The local inverse is specified by
\begin{equation}
 s=S(v)=\int_0^v\frac{\xi^3\,\dd\xi}{\sqrt{1-\xi^4}\sqrt{1-\xi^6}}
 =\frac{v^4}{4}+\frac{v^8}{8}+O(v^{10}).
 \label{vchart}
\end{equation}
On $\Gamma_1$, $\arg s=\phi-\pi$. Passing below the origin in $s/X_*$ takes us to $\Gamma_2$, where $s=(t-1)X_*$ for $t>1$ and initially $\arg v=\phi/4$. This choice of fourth root matters. Its continuation enters a neighbourhood of $u=1$ in which $|\log u|$ decreases exponentially. The resulting spiral ends at the physical horizon. A local winding there multiplies a pure ingoing Frobenius solution by a nonzero constant and leaves the pole condition unchanged. The two legs in figure~\ref{figpath} describe the continuation of an exterior solution. No causal signal travels from the interior to the boundary.

Define the optical frequency ${\mathcal Z}=\omega X_*$ and $N=\operatorname{Re}{\mathcal Z}$. At zero momentum normalize the boundary and horizon solutions by $\psi_{\rm bdy}\sim\sqrt{\pi\omega X/2}\,J_1(\omega X)$ at the boundary and $\psi_{\rm in}\sim e^{i\omega s}$ at the horizon, with the latter normalization defined by the ingoing Frobenius series. A pole occurs when their Wronskian vanishes. For any fixed $M_0$ and $|\operatorname{Im} {\mathcal Z}|\le M_0$, we find as $N\to+\infty$
\begin{equation}
 \mathcal D({\mathcal Z})\equiv\frac{e^{i({\mathcal Z}-3\pi/4)}}{i\omega}W_X(\psi_{\rm bdy},\psi_{\rm in})
 =1-2\cos(3\pi/8)e^{2i{\mathcal Z}}+O_{M_0}\!\left(\frac{\log N}{N}\right).
 \label{stripdet}
\end{equation}
Here $W_X(a,b)=ab_X-a_Xb$. The inverse-square term in Eq.~\eqref{insert} gives the Bessel index $\nu=3/8$. The lower bypass converts the horizon wave to $e^{i\omega s}+\mathcal B e^{-i\omega s}$ at leading order, with $\mathcal B=-2i\cos(\pi\nu)$. The other phase in the Wronskian comes from the regular boundary wave $\cos(\omega X-3\pi/4)$. Appendix~\ref{connection} controls the error along both legs.

The leading determinant has simple, equally spaced zeros. On circles of radius $K\log n/n$ about these zeros its magnitude exceeds the error for sufficiently large fixed $K$. Rouch\'e's theorem gives one simple zero in each circle. Periodicity of the leading term bounds it away from the error outside the circles. Hence any fixed strip containing the asymptotic line in its interior has precisely one large-$n$ sequence,
\begin{equation}
 \omega_n X_*=\pi n+\frac i2\log[2\cos(3\pi/8)]+O(\log n/n).
 \label{quant}
\end{equation}
This estimate controls the net contribution to the physical determinant in the stated strip. It gives no separate finite-$n$ bound on each competing reflection and leaves other frequency directions open. The single-reflection assumption used in section~\ref{cold} concerns a different problem, the continuation of the finite-density response.

A check away from the poles tests the normalization as well as the zeros. For the three offsets in figure~\ref{figpath}, the largest absolute discrepancy decreases from $6.67\times10^{-3}$ at $n=8$ to $5.27\times10^{-4}$ at $n=128$. We evaluate the Wronskian at $t=X/X_*=1/2$, continuing the ingoing wave from $t=5$ around $t=1$ on a lower semicircle of radius $1/(\pi n)$. At $n=64$, increasing the radius by $50\%$, moving the starting point to $t=6$ and tightening the integration tolerance change the determinant by less than $2.1\times10^{-9}$ at all three offsets.

\subsection{Directional spectroscopy of the interior}
Consider a current polarized along $y$. At each overtone we follow the same pole as we add a small momentum along $x$ or $x_3$. At $n=128$, equal increments in squared momentum shift the oscillation frequency about $6.4$ times as much along the field as across it. Why does this disparity grow with overtone number even though both waves encounter the same singularity? The simple zeros identified by the strip estimate allow us to perturb each pole at fixed polarization and boundary conditions.

Set $D_i=\partial_{k_i^2}\omega_n|_{\mathbf k=0}$ and $T_i=2X_*\omega_nD_i$. Rescaling Eq.~\eqref{insert} gives a parallel perturbation of strength $k_\parallel^2/(8\sqrt\omega)$ and a perpendicular one of strength $k_\perp^2/(4\omega)$. The parallel term is concentrated near the endpoint. Across the field, each logarithmic interval in $|s|$ contributes equally to $\int\dd s/s$ between the wavelength and the outer scale. This produces the logarithm. The resulting matched predictions are
\begin{align}
 T_\parallel &= (1.83240146+0.92693377i)\sqrt n+0.72272981+o(1),\nonumber\\
 T_\perp &=\tfrac14\log n+2.12788254+0.23416126i+o(1).
 \label{main}
\end{align}
Since $\omega_n\sim\pi n/X_*$, the parallel derivative decreases as $n^{-1/2}$ while the perpendicular one decreases as $(\log n)/n$. In physical units $D_i$ carries the additional factor $E^{-1/2}$. Both results concern the derivative at zero momentum, with the overtone limit taken afterwards.

The transverse logarithm is the marginal case $\alpha_\perp=1$ of the overtone diagnostic~\cite{hear}. To turn these powers into a quantitative test, we need the connection amplitudes on a specified sheet.

For $t=\omega s$ we continue from $\arg t=-\pi$ to zero in the limiting inner problem. If the connection ratio is $\mathcal B/A_{\rm in}$, the variation of $\log(\mathcal B/A_{\rm in})+2i\omega X_*$ vanishes at a shifted pole to leading order, including the outer propagation correction. The estimates in appendix~\ref{connection} control the leading momentum derivatives. The constants in Eq.~\eqref{main} require a further finite matching calculation.

Normalize the outgoing Hankel wave $F(t)$ to unit amplitude as in appendix~\ref{connection}. The parallel insertion adds $\epsilon t^{-3/2}$ to the squared wave number, with $\epsilon=k_\parallel^2/(8\sqrt\omega)$. Integrating $W(F,\partial_\epsilon F)'=-t^{-3/2}F^2$ from the outgoing end to the left gives $\partial_\epsilon\log(\mathcal B/A_{\rm in})=-\mathcal I/(2i\mathcal B)$ at $A_{\rm in}=1$, where

\begin{equation}
 \mathcal I=\int_{\mathcal C}t^{-3/2}F(t)^2\dd t,\qquad
 C_\parallel=-\frac{\sqrt{\pi/X_*}}{16\mathcal B}\mathcal I .
\end{equation}

The finite part and the outer integrals are evaluated in appendix~\ref{connection}. 
For perpendicular momentum the local Coulomb term has Whittaker parameter $i k_\perp^2/(8\omega)$. The gamma product of the connection gives $L=\log2-[\Psi(1/2+\nu)+\Psi(1/2-\nu)]/2$, with $\Psi$ the digamma function. The left continuation $\arg s=-\pi$ adds $i\pi/4$ to the finite outer integral. Combining with $\log(-i\omega)/4$ yields $T_\perp=I_\perp+[\log(i\pi n/X_*)+L]/4+o(1)$.

We test these predictions entirely in the exterior. With $y=u^2$, we match two Frobenius solutions of Eq.~\eqref{ewave}, one behaving as $y$ at the boundary and the other as $(1-y)^{-i\omega/\sqrt{24}}$ at the horizon. Their Wronskian determines both the poles through $W=0$ and the derivatives through $D_i=-W_{k_i^2}/W_\omega$. Only the asymptotic phase initializes the search.\footnote{In units of $\sqrt E$ we obtain $11.615540918-8.698462363i$ for $n=5$. Ref.~\cite[table~1]{IKM} reports $11.6164-8.70476i$ for the corresponding $n'=4$ mode. Integrating between short series at the two endpoints reproduces our fifth frequency to within $2.3\times10^{-8}$.}

\begin{figure}[!htb]\centering
\includegraphics[width=\linewidth]{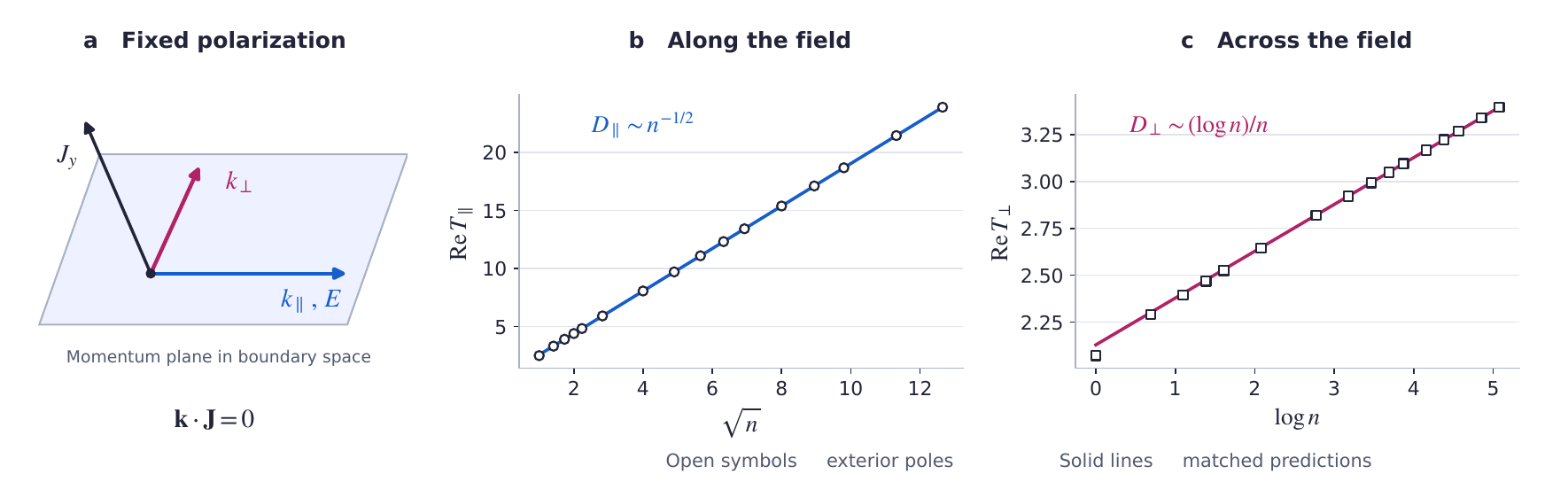}
\caption{Directional spectroscopy on the driven D7. (a) The electric field lies along $x$. Momentum rotates in the boundary $x,x_3$ plane while the current polarization remains along $y$. (b,c) The real parts of $T_i=2X_*\omega_n D_i$ approach straight lines in $\sqrt n$ and $\log n$, respectively. The annotations give the corresponding scalings of the unrescaled derivatives $D_i=\partial_{k_i^2}\omega_n|_{\mathbf{k}=0}$.}\label{figdirections}
\end{figure}

Figure~\ref{overview}(b) shows the decreasing pole derivatives $D_i$. In figure~\ref{figdirections} we multiply each complex derivative by $2X_*\omega_n$ before taking the real part. The leading terms then give straight lines in $\sqrt n$ and $\log n$, respectively. Subtracting $T_i(n/2)$ from $T_i(n)$ removes the finite constants. At $n=160$ the slopes agree with the predicted complex coefficients to $0.0156\%$ along the field and $0.161\%$ across it. At this overtone, matching at $y=0.52$ with 1850 terms and 355 decimal digits and at $y=0.54$ with 2050 terms and 390 digits gives the same derivatives to eight decimal places.

The ratio of the shifts thus grows as $\sqrt n/\log n$. Rotating the momentum changes how strongly a fixed polarization samples the same interior.

\section{Complex singularities at finite density}\label{cold}
At nonzero density with the drive switched off, the timelike spectral density has a small oscillatory remainder. In physical units its period at zero spatial momentum approaches $2\pi d^{1/3}/\sqrt3$ and its envelope contains $\exp(-\omega/d^{1/3})$. What fixes this period, and which part of the signal depends on the operator?

\subsection{A common optical phase for two operators}\label{densitymatch}
Rotational symmetry now makes all spatial directions equivalent. We compare the conserved flavour current with the first vector harmonic on the internal sphere. The $\ell=1$ vector is a distinct operator of dimension four in the vacuum spectrum~\cite{meson}. Comparing the two calls for separately normalized sources. They have the same principal optical phase, allowing the common exponential to cancel in a ratio. This separation between phase and operator dependence is related to the question of universality raised in Ref.~\cite{r18}. Our large-frequency limit keeps the harmonic fixed and differentiates in momentum before taking the limit.

The embedding is massless and the bath is at zero temperature~\cite{ko,osm}. The only field strength is the radial electric flux sustaining the density $d>0$.

Before rescaling, set $H_d=1+d^2z^6$. The nonzero components in the original Poincar\'e chart are
\begin{equation}
 G_{tt}=-\frac1{z^2 H_d},\qquad G_{zz}=\frac1{z^2 H_d},\qquad
 G_{ij}=\frac{\delta_{ij}}{z^2},\qquad G_{ab}=\gamma^{(3)}_{ab}.
\end{equation}
The determinant contributes $z^{-5}/\sqrt{H_d}$ to the measure. Its effect survives in the optical weight and hence in the indicial equation.
Measure momenta in units of $d^{1/3}$ and distances in $d^{-1/3}$. In these units ${H_d}=1+z^6$ and $P=\sqrt {H_d}/z$.

For momentum along $x$, use the transverse gauge field $a_yY_\ell$ with scalar sphere harmonic of eigenvalue $\lambda=\ell(\ell+2)$. Transverse rotations separate it from scalar and longitudinal fluctuations~\cite{ammon,meson}. The DBI density $-z^{-5}\sqrt{1-z^4 A_t'^2}$ gives $|A_t'|=dz/\sqrt{1+d^2z^6}$ before rescaling. We normalize each source by its own vacuum correlator. In the quadratic determinant its antisymmetric inverse contracts to zero against the symmetric product of derivatives of $a_y$. The Wess--Zumino term with external $C_4$ projects onto internal field strengths, absent for this polarization. Equivalently, the linearized Wess--Zumino source involves the pullback of $F_5\wedge\delta F$. The internal five-form has zero pullback to the three-sphere, while the AdS volume form wedges to zero with every field strength containing $dy$. The resulting equation for $\psi=\sqrt P\,a_y$ is
\begin{equation}
 \psi''=\left[Q^2+V+k^2(C-1)+\lambda U\right]\psi,\quad
 V=\frac{3(1+10z^6)}{4z^2{H_d}^2},\quad C=\frac1{H_d},\quad U=\frac{C}{z^2}.
 \label{wave}
\end{equation}
Here $Q^2=\Omega^2+k^2$ in Euclidean signature. We differentiate in $b=k^2/Q^2$ at fixed $Q$ before the large-$Q$ limit. At real timelike momentum $Q=-i\sqrt{\omega^2-k^2}$ on the retarded branch. This choice removes the trivial shift of the leading vacuum phase.

Set $w=\sqrt{\omega^2-k^2}$ in density units. Figure~\ref{overview}(c) shows the six roots $z_m=e^{i(2m+1)\pi/6}$ of $H_d=1+z^6$. For $w>0$ the return factor $e^{2iwz_m}$ decays in the upper half-plane. The roots at angles $\pi/6$ and $5\pi/6$ give conjugate phases with damping $e^{-w}$, whereas the root at $\pi/2$ gives $e^{-2w}$. We use $z_*=e^{i\pi/6}$ for the positive oscillatory phase $e^{-w+i\sqrt3w}$. This comparison orders the candidate direct returns. Whether they contribute depends on the continuation of the physical wave. The real infrared endpoint at $z=\infty$ has infinite optical distance.

We can test this identification before attempting any local matching. Let $\delta_\ell=\rho_\ell/\rho_\ell^{\rm vac}-1$. A damped cosine fitted to four consecutive samples of $\delta_0$ with both decay rate and frequency free gives $(1.00127,1.73040)$ at $w=15$ and $(1.000007,1.732041)$ at $w=240$. Under the single-return interpretation these numbers locate the root independently of the angular response.

\subsection{Logarithms and the first connection correction}\label{logmatch}
The phase alone cannot tell us how strongly the operators couple to the root. To isolate this dependence set $r=z/z_*$, $s=r-1$ and $q=Qz_*$. In the rescaled equation the momentum and harmonic terms are $bq^2 f$ and $\lambda g$, with $f=r^6/(1-r^6)$ and $g=1/[r^2(1-r^6)]$. Both start as $-1/(6s)$. Integrating either pole down to a distance of order $1/|q|$ gives a logarithm. The factor of three distinguishing the angular slope is the eigenvalue $\lambda_1=3$.

We first compute the complex amplitude of a single reflection. Its jump $J_\ell$ is an auxiliary quantity. The timelike spectrum measures a real oscillation from which we will extract amplitude ratios.

Continue the same exterior decaying solution inward below and above $r=1$. Let $J_\ell$ be the difference of the two source-normalized responses, divided by $Q^{2\ell+2}$ and the common action normalization. We take the response to be $-2(\ell+1)$ times the normalizable coefficient in the unit-source solution. An overall orientation sign cancels. The large-argument coefficient of the normalized vacuum Bessel wave is proportional to $[2^\ell\Gamma(\ell+1)]^{-1}$. Squaring it in the response explains the factor four in
\begin{equation}
 {\mathcal X}(q)=q^{-1}\partial_b\log J_0\big|_0,\qquad
 {\mathcal Y}(q)=q\log[4J_1(q,0)/J_0(q,0)] .
 \label{xy}
\end{equation}
Choose the branch on which the logarithm in ${\mathcal Y}$ tends to zero.

Matching the local Whittaker solution to the outer wave cancels the arbitrary matching radius (appendix~\ref{densityapp}). At leading order we obtain

\begin{equation}
 {\mathcal X}=-\tfrac16\log q+L_f+o(1),\qquad
 {\mathcal Y}=-\tfrac12\log q+3L_g+o(1).
 \label{jump}
\end{equation}
Here $L_f=-0.21882613$ and $L_g=0.68807356$. The cancellation ${\mathcal X}-{\mathcal Y}/3\to-\pi/(2\sqrt3)$ follows directly from $-\int_0^1(f-g)\,\dd r$ with the UV finite part. It removes the local connection constant and probes the rest of the radial interval.

For the first correction it matters that the potential itself has a simple pole in addition to its inverse-square term. The Whittaker parameter is $\kappa_\ell=bq/12+a_\ell/q$, where $a_0=-1/32$ and $a_1=7/32$. The first derivative in momentum is taken at zero before the frequency limit. At fixed $bq^2$ the outer round-trip exponent contains only odd powers of $1/q$ after its leading term. Appendix~\ref{densityapp} also checks the endpoints and derives the quadratic term in the logarithm of the connection.

The common $1/(16s)$ pole in the kinetic potential gives the shift $-1/32$ in both $a_\ell$. It survives the angular difference because the quadratic contribution is $-\pi^2\kappa^2$. In ${\mathcal X}$ the mixed term is $-2\pi^2a_0/(12q)$ and in ${\mathcal Y}$ the difference is $-\pi^2(a_1^2-a_0^2)/q$. Thus with $\mathcal A=\pi^2/192$ the local prediction is
\begin{align}
 {\mathcal X}&=L_f-\tfrac16\log q+\mathcal A/q+\cdots,\\
 {\mathcal Y}&=3L_g-\tfrac12\log q-9\mathcal A/q+\cdots .
\label{subjump}\end{align}
The angular correction is nine times larger in magnitude than the momentum correction and has the opposite sign. This difference will matter when we compare the two slopes at finite Euclidean order.
\subsection{Tests in the spectrum and the Euclidean expansion}\label{actions}
We test the logarithms in three ways. The timelike spectrum gives the observable signal. Continuing the wave on opposite sides of the root isolates the reflected contribution. Finally, the large-order Euclidean coefficients test whether the same logarithms can be recovered from an expansion at the boundary.

\begin{figure}[!htb]\centering\includegraphics[width=.82\linewidth]{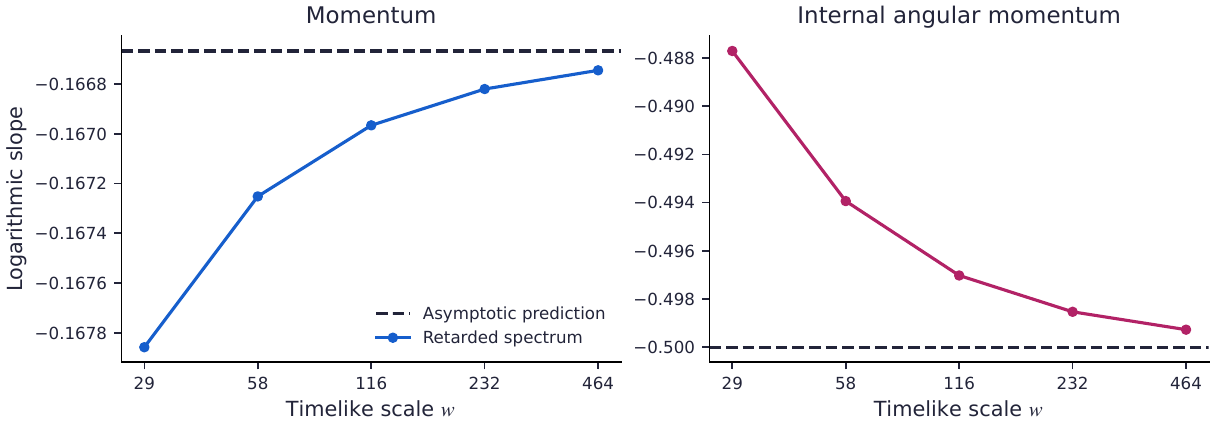}\caption{\small Slopes from the retarded solution at successive doublings. The horizontal lines are predictions from Eq.~\eqref{jump}. The two spectral measurements approach different slopes despite a common period.}\label{figphysical}\end{figure}

\lead{Timelike response.} With $Q=-iw$, the pure inverse powers of the density expansion are real away from threshold. We solve the retarded problem directly and remove the vacuum contribution. To resolve the exponentially small signal we evolve the logarithmic derivative in $wz$ from $1.5w+i(0.7w+40)$ vertically to the real axis and then to $wz=1$, using multiprecision Taylor series. For the two harmonics the vacuum phase alternates in sign. Using the carrier determined in section~\ref{densitymatch}, define
\begin{equation}
 S_\ell=\frac{(-1)^\ell e^w}{2\sqrt2}\delta_\ell
 \simeq\mathrm{Re}\left[e^{i\sqrt3w}\mathcal E_\ell(w,b)\right].
\end{equation}
For a single return $\mathcal E_1/\mathcal E_0=4J_1/J_0$. Real samples a quarter period apart alternate between the two quadratures. Interpolating the slowly varying envelopes gives the estimators
\begin{equation}
 \widehat {\mathcal X}=\frac{\partial_b \mathcal E_0}{q \mathcal E_0},\qquad
 \widehat {\mathcal Y}=q\log(\mathcal E_1/\mathcal E_0),\qquad q=w e^{-i\pi/3}.
\end{equation}
In figure~\ref{figphysical}, $\Delta F(t)=[F(t)-F(t/2)]/\log2$ measures the logarithmic slope. The spectral estimates approach $-1/6$ for momentum and $-1/2$ for the angular response, despite the common oscillation period.

\lead{Complex continuation.} We integrate on opposite sides of the root and evaluate the jump from the Wronskian where the paths rejoin. At $w=464.33$ both complex diagnostics agree with the spectral estimates within $7\times10^{-9}$ even though the singlet signal is of order $10^{-202}$. Subtracting the leading expressions in Eq.~\eqref{jump} and multiplying by $q$ isolates the connection correction. At $w=1536$ the real parts are $0.05161$ and $-0.46192$, close to the predictions $\mathcal A\simeq0.05140$ and $-9\mathcal A\simeq-0.46264$.

\lead{Euclidean coefficients.} With the normalization of $J_\ell$, the vacuum-subtracted responses have the formal expansion $\sum_{j\ge1}c_{\ell j}(b)Q^{-6j}$. Define
\begin{equation}
 x_j=\frac{\partial_b c_{0j}(0)}{j c_{0j}(0)},\qquad
 y_j=j\left(\frac{4c_{1j}(0)}{c_{0j}(0)}-1\right).
\end{equation}

\begin{figure}[!htb]\centering\includegraphics[width=.88\linewidth]{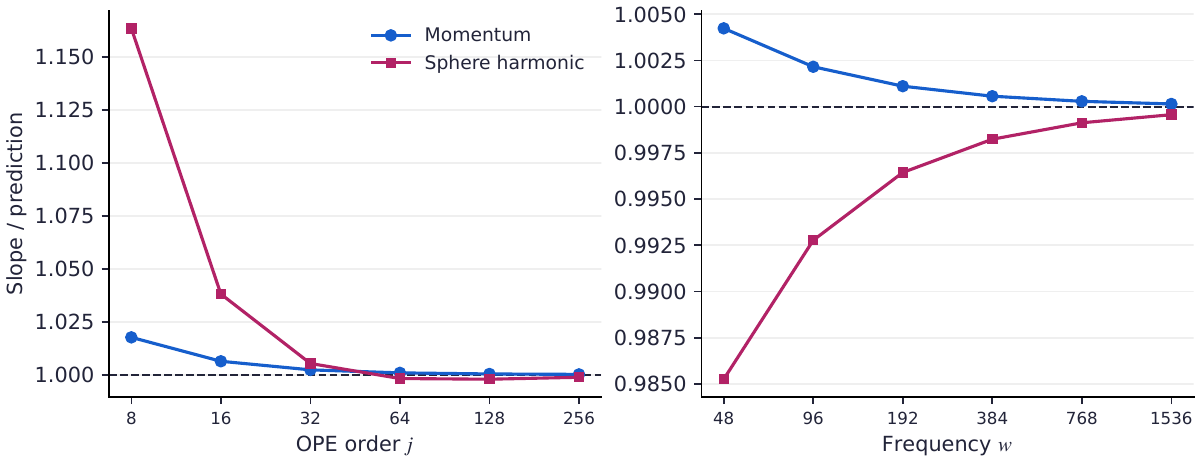}\caption{\small Each slope is divided by its own prediction. The vertical ranges differ. Left, the Euclidean series. Right, the real part of the complex jump diagnostic. The points show finite-order or finite-frequency drift, with no fitted normalization.}\label{figslopes}\end{figure}

If the first returns dominate, the weight $q^{6j-1}e^{-2q}$ peaks near $q=3j$ (appendix~\ref{densityapp}). Frequency logarithms thus become logarithms of order. Figure~\ref{figslopes} tests the predicted Euclidean slopes $-1/2$ for $x_j$ and $-1/6$ for $y_j$ without fitting.

\begin{figure}[!htb]\centering
\includegraphics[width=.96\linewidth]{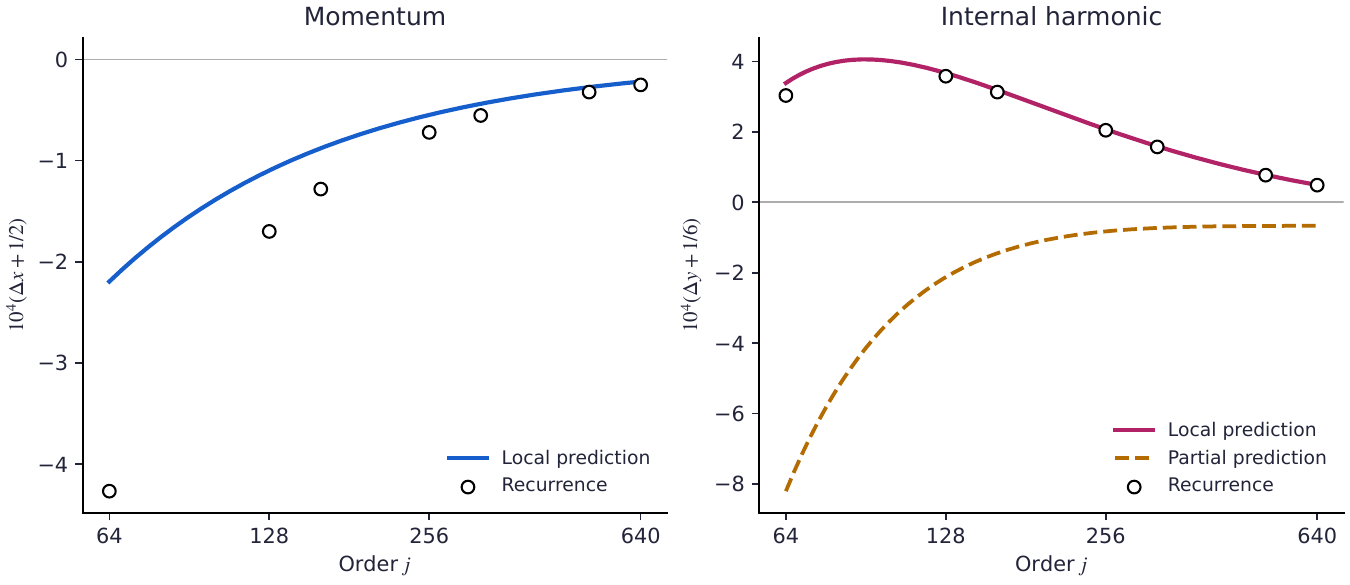}
\caption{Finite-order corrections to the Euclidean doubling slopes. Open circles use the original DBI recurrence. Solid curves use Eq.~\eqref{drift}. The dashed curve omits the quadratic term in the logarithm of the local connection. The vertical scales differ.}\label{figdrift}
\end{figure}

To find their first corrections, let $\langle\cdot\rangle$ denote the normalized average in the preceding weight. In $x_j=\langle q{\mathcal X}\rangle/j$ the new term gives $\mathcal A/j$. In $y_j=j\langle\exp({\mathcal Y}/q)-1\rangle$ it gives $-9\mathcal A j\langle q^{-2}\rangle=-\mathcal A/j+O(j^{-2})$. The square of the leading logarithm must also be retained. With $x_0=3L_f-\frac12\log(3j)$ and $y_0=L_g-\frac16\log(3j)$, the resulting approximation is
\begin{align}
 x_j&\simeq x_0+\frac{\mathcal A-1/24}{j},\\
 y_j&\simeq y_0+\frac{y_0/6+1/24+y_0^2/2-\mathcal A}{j}.
\label{drift}\end{align}
We evaluate the recurrence through $j=640$. The angular drift tests two separate effects. Exponentiating the jump generates the term $y_0^2/2$, while the connection shifts the result by $-\mathcal A$. Only the full prediction captures the turnover in figure~\ref{figdrift}.

At $j=640$ the recurrence differs from the predicted slopes by $5.33\times10^{-7}$ in the angular channel and $3.26\times10^{-6}$ in the momentum channel. Unweighted fits of the logarithm of each absolute residual against $\log j$ at $j=64,128,160,256,320,512,640$ give effective decay powers of $1.81$ and $1.80$, respectively. These finite-range fits allow logarithmic factors.

\lead{Scope of the comparison.} The matching describes one reflection on a specified sheet. For the six direct actions $S_m=2z_m$ the phases $S_m^{-6j}$ agree. A composite return could have the same action, since $S_0+S_2=S_1$. On the physical timelike ray this example has magnitude $e^{-2w}$ and is exponentially smaller than the oscillating pair. In the Euclidean expansion there is no corresponding suppression by action modulus. The tests constrain the net signal, leaving the global Stokes decomposition open.

\subsection{What can be reconstructed?}\label{localuv}
In the optical frame $\dd s^2=A(-\dd t^2+\dd z^2)+B\dd\mathbf{x}^2+\dd\Omega_3^2$, let $A\sim s^a$ and $C=A/B\sim s^c$. For $a\ne-2$, radial distance gives $p_t=a/(a+2)$ and $p_x=(a-c)/(a+2)$. Within the simple-pole model the two logarithms support $a=c=-1$, hence $p_t=-1$, $p_x=0$. These are complex radial powers. For a varying sphere radius the second insertion probes $A/R^2$ and this inference needs additional data.

The real endpoint of the density solution has $A\sim z^{-8}$ and $B\sim z^{-2}$. Its radial distance to infinity scales as $z^{-3}$, giving $(p_t,p_x)=(4/3,1/3)$. By contrast, at a complex root the vanishing spatial exponent follows from the regular $B=z^{-2}$. Neither pair describes a vacuum Kasner cosmology. At $a=-2$ radial distance is logarithmic and the power conversion fails.

The angular logarithm comes from integrating a simple pole. Removing its residue should erase the logarithm even if the singlet still reflects at the same location. As a test within the effective wave equation, we hold $V,C$ fixed and vary only the angular weight $U$ in Eq.~\eqref{wave},
\begin{equation}
 U=\frac{1+\eta z^6}{z^2 {H_d}},\qquad
 g_\eta=(1-\eta)g+\eta/r^2,\qquad 0\leq\eta\leq1 .
\end{equation}
The deformation varies $\eta$ at fixed $\ell$, eigenvalue and UV source normalization. Because $V$ and $C$ are independent of $\eta$, the roots and the entire singlet equation remain unchanged exactly. At $\eta=1$ the angular weight reduces to $1/z^2$. Its pole at $z_*$ cancels, removing the leading logarithm of $\mathcal Y_\eta$ while leaving the momentum diagnostic $\mathcal X$ unchanged. A radius $R^2=(1+\eta z^6)^{-1}$ with a compensating change in the reduced coupling realizes this variation at the level of the wave equation. We assume no top-down embedding for $\eta\ne0$. Since $\mathrm{FP}\int_0^1r^{-2}dr=-1$, matching gives
\begin{equation}
 {\mathcal Y}_\eta=-\tfrac12(1-\eta)\log q+3[(1-\eta)L_g+\eta]+o(1).
\end{equation}
We repeat the retarded and bypass calculations independently, without imposing a logarithmic slope.

\begin{figure}[!htb]\centering
\includegraphics[width=\linewidth]{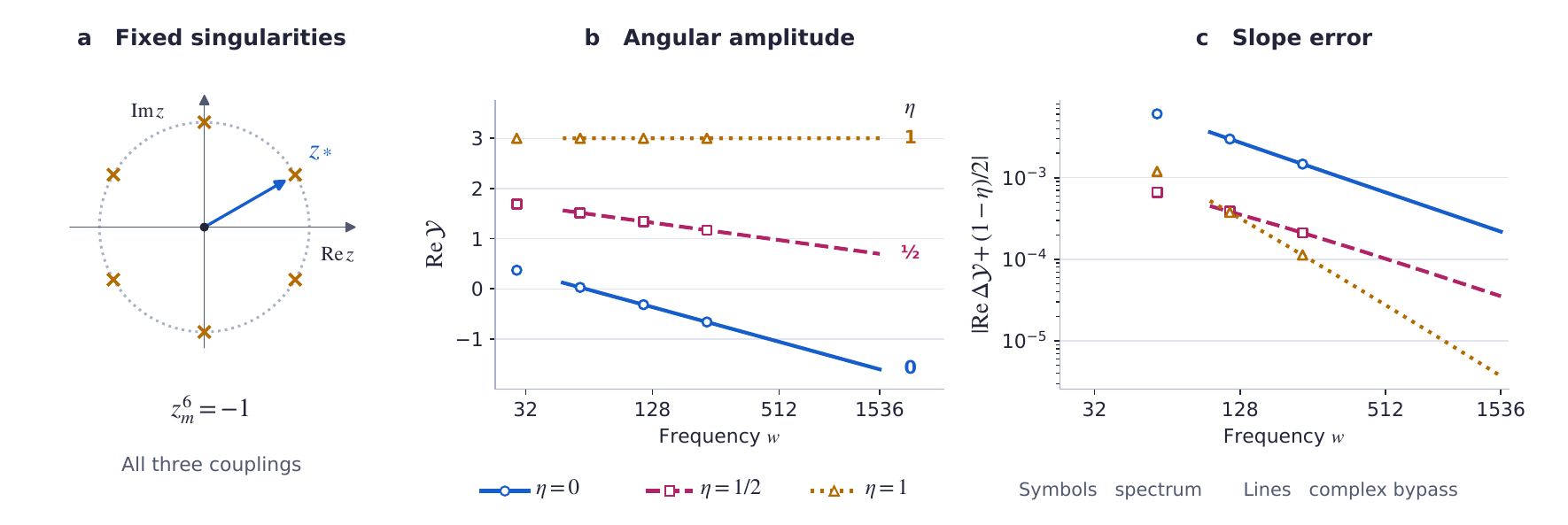}
\caption{Changing the angular coupling at fixed singlet equation. (a) The singularities at $z_m^6=-1$ are common to all three choices of $\eta$. The arrow marks the representative root $z_*=e^{i\pi/6}$. (b) The angular amplitude approaches a constant at $\eta=1$. (c) The absolute deviation of its real doubling slope from $-(1-\eta)/2$ decreases with frequency. Symbols refer to the spectral estimator $\widehat{\mathcal Y}$ and lines to $\mathcal Y$ from the complex bypass.}\label{figcontrol}
\end{figure}

The disappearance of the logarithm is visible in figure~\ref{figcontrol}. For $\eta=1$ the two real amplitudes approach the predicted constant three, giving $3.000032$ and $3.000001$ at $w=232.17$ and $1536$, respectively. A reconstruction that imposed the DBI angular residue on all three spectra would fail. This check is independent of the series inversion. It still assumes the same carrier and UV indices.

The deformation also tests the subleading correction independently of the logarithmic slope. Write ${\mathcal Y}_\eta^{(0)}$ for the logarithm and constant above. The angular residue replaces $a_1$ by $(1-\eta)/4-1/32$ while leaving $a_0$ fixed. The matching argument in section~\ref{logmatch} gives
\[
 q({\mathcal Y}_\eta-{\mathcal Y}_\eta^{(0)})\ \longrightarrow\
 -\frac{\pi^2}{64}(1-\eta)(3-4\eta).
\]
At $\eta=3/4$ this coefficient vanishes although the logarithm remains. At $w=3072$ the real parts of the scaled differences for $\eta=1/2,3/4,7/8$ are $-0.07735,-0.00068,0.00873$, compared with $-0.07711,0,0.00964$. Varying the bypass radius from $1.2/w$ to $0.7/w$ changes these real parts by less than $10^{-5}$. The change of sign tests the contribution of the common kinetic pole.

The Euclidean series also determines local coefficients of $V,C,U$ order by order. After lower orders have been subtracted, each new coefficient multiplies a positive vacuum moment (appendix~\ref{densityapp}). The DBI identity $z^2 U=C$ then provides an independent consistency test. Any finite truncation leaves the continuation ambiguous. The deformation above illustrates the separate role of operator choice, since the singlet data alone remain identical even as the angular logarithm disappears.

\section{Discussion and outlook}\label{discussion}
Can one hear an emergent singularity in cold holographic matter? For the driven D3/D7 conductor the answer is a qualified yes. Rotating the momentum of a transverse current reveals two distinct scaling laws within a single sequence of resonances. Both probe the anisotropy of the same interior singularity. The neutral defect shows why identifying the geometry need not identify the state that produced it. At finite density, changing the angular coupling in the wave equation can erase a leading spectral signature even when the complex root stays fixed.

The horizon in the driven conductor belongs to the flavour sector. The ambient AdS geometry has no corresponding curvature singularity. Even the offset of a sequence of nearly equally spaced resonances depends on the kinetic weight in the DBI action, so interpreting these resonances requires the propagation law of the current.

There is a further issue before any local interpretation is possible. A calculation at a radial singularity can give a perfectly well-defined scattering amplitude even when the solution selected by the boundary conditions never encounters that singularity. The holographic veils of Ref.~\cite{veil} illustrate the obstruction. In our conductor we can follow the incoming anti-Stokes path on the exterior sheet and deform it to the real radial trajectory with the prescribed horizon bypass. This identifies the endpoint with the real interior. To determine its effect on a pole we also have to transport the ingoing solution from the physical horizon. Controlling the spectral determinant away from its zeros allows us to count the zeros and establish which connection supplies the leading term. The control is uniform in a strip of bounded $\operatorname{Im}(\omega X_*)$. Other directions in the complex frequency plane may admit other families of resonances.

The spacing measures the optical distance to the endpoint. The momentum derivatives measure how rapidly the cost of a spatial gradient grows on approaching it. Along the current the perturbation concentrates close to the endpoint. Across the current each logarithmic interval of optical distance contributes at the same order, which accounts for the logarithm in the dispersion. In the DBI frame the measurements determine $(1-p_i)/(1-p_t)=1/4$ and $1/2$, respectively. They leave $p_t$ separately undetermined. The Kasner-like powers quoted in section~\ref{D7} use the specific brane solution to supply the missing information. There is no vacuum Einstein constraint available for this effective metric.

At finite density, comparing the flavour current with an operator carrying angular momentum separates the position of the root from its coupling. The real infrared end is at infinite optical distance, whereas the oscillatory signal considered here comes from complex roots at finite distance. The angular gradient measures the redshift divided by the squared internal radius. Varying that radius in the reduced wave equation while holding the singlet data fixed allows the angular logarithm to vanish. The singlet still oscillates with the same period. An absent logarithm in one channel can therefore indicate a vanishing coupling even when the wave reaches the same root.

The first correction gives a more sensitive test of this interpretation than a fit to the limiting slope. The angular data initially drift away from the limiting value before turning back. The local connection accounts for the turn once its quadratic term and the conversion from a logarithm to a response are both retained. The deformation in section~\ref{localuv} further separates the two effects by reversing the sign of the connection correction before the leading logarithm disappears. The comparison with large Euclidean orders assumes that other reflections do not contribute at the same action with comparable weight. The direct timelike calculation tests that inference independently. At $w=464.33$ the signal is already of order $10^{-202}$. The modest error amplification in the inversion of supplied coefficients gives little guidance about how accurately such coefficients could be extracted from measurements.

Even complete knowledge of a retarded tensor can leave the physical preparation ambiguous. On the D3/D5 defect a driven state dissipates energy into the bath while its thermal counterpart carries no mean current. A measurement of that current would distinguish them immediately. The more restrictive question is what can be learned from fluctuations alone. Matching the effective scale makes every singlet retarded two-point function coincide, including its continuation to complex time. This equality relies on the null background and the four-dimensional gauge action of the neutral equatorial defect. The driven D7 illustrates how readily it can fail.

A pulse between the two current insertions measures the variation of the quadratic action at fixed bath temperature. Charge conjugation forces this response to vanish in the neutral equilibrium state. Its sign in the driven state measures the orientation of the bias relative to the pulse. The stronger complex-time divergence of the varied response follows from the motion of the branch point. The finite-delay protocol recovers the same bias without analytic continuation. In the language of quantum information, distinguishability here depends on which measurements are available. Equality of the retarded functions places no general requirement on higher noise cumulants or on the density matrices.

The main limitation of the geometric interpretation is the loss of control of the classical brane action at large curvature. A useful next step would be to introduce a flavour mass and approach the density threshold $\mu=m$ from above. The internal radius then becomes dynamical, so a joint analysis of current and embedding fluctuations could test which geometric information survives mode mixing. Including flavour backreaction would address a different question. Energy transfer to the adjoint sector introduces a time scale for heating. Comparing it with the decay time of the measured modes would delimit the regime in which stationary spectroscopy remains reliable.

A complementary test would be to study directional spectroscopy in a holographic Weyl semimetal~\cite{WSM}. There an axial background selects a spatial direction even in equilibrium. One could follow a transverse pole as the momentum rotates relative to this axis and compare its large-overtone shifts with those of the driven conductor. Which features of the two dispersion laws follow from broken rotational symmetry alone, and which require a steady flow of energy into the bath?

\acknowledgments
We thank Sean Hartnoll and Andreas Karch for helpful correspondence
and insightful comments. We are also grateful to Reza Mohammadi
Mozaffar for carefully reading the manuscript and providing valuable
suggestions.

OpenAI's ChatGPT was used to assist with analytical calculations,
numerical implementations and literature searches. The author takes
full responsibility for the scientific content of this work.

\appendix

\section{Analytic continuation and asymptotic matching}\label{connection}

We construct the two optical paths, estimate the boundary and horizon solutions on these paths, and control their first variations. The finite terms of the dispersion laws require an additional matching step.

\lead{Continuation of the optical paths.} We first construct the lift of $\Gamma_1$ introduced in section~\ref{stripsec}. In this appendix $h$ denotes the optical square root until we turn to the finite outer integrals.

In $0<\arg u<\pi/4$ there are no zeros of $fg$. Write $h=\sqrt{fg}$ on the exterior sheet. The first nonreal zero above the positive axis has argument $\pi/3$. Thus $X$ is single valued in the sector. Uniformly out to its edges,
\begin{equation}
 h=-u^5\sqrt{(1-u^{-4})(1-u^{-6})},\qquad
 X=X_*+\frac{1}{4u^4}+O(|u|^{-8})\qquad (|u|\to\infty).
\end{equation}
Indeed, the integral on a connecting arc of radius $R$ is $O(R^{-4})$. Hence all directions in the sector have the same limit. Along its upper edge,
\begin{equation}
 \frac{dX(re^{i\pi/4})}{dr}=\frac{e^{i\pi/4}}{\sqrt{(1+r^4)(1+ir^6)}},\qquad
 \beta(r)=\arg\frac{dX}{dr}=\frac{\pi}{4}-\frac12\arctan r^6 .
\end{equation}
Every tangent has angle between $0$ and $\pi/4$, so $\phi=\arg X_*$ also lies strictly between them. 

For the limiting frequency direction $\arg\omega=-\phi$, define
\[
 F(u)=\operatorname{Im}\big(e^{-i\phi}X(u)\big).
\]
The required path $\Gamma_1$ lies on $F=0$. Since $|\nabla F|=|1/h|>0$ in the sector, this level set has no junctions. Its endpoints follow from four boundary tests.

\textit{Upper edge.} The derivative of $F$ has the sign of $\sin(\beta-\phi)$. It changes sign once from positive to negative. Since $F$ vanishes at both ends, it is strictly positive everywhere between them.

\textit{Real edge.} In the exterior $X$ is real and positive. In the interior $X-X_*$ is real and positive. Both give $F<0$. On a small upper semicircle about the horizon, $X=-\log(1-u)/\sqrt{24}+O(1)$. The real part diverges uniformly while the imaginary part stays bounded, so $F<0$ there as well.

\textit{Small and large arcs.} With $u=re^{i\theta}$ one has
\[
 F=r\sin(\theta-\phi)+O(r^5)\quad(r\to0),\qquad
 F=-\frac{\sin(4\theta+\phi)}{4r^4}+O(r^{-8})\quad(r\to\infty).
\]
Each leading term has exactly one simple zero in the angular interval. The expansions also hold after angular differentiation, so the exact functions each have one zero for sufficiently small and large radii, respectively.

\textit{Connection.} Truncate the sector at these arcs and excise the horizon semicircle. The regular zero set can end only at the two crossings. Closed components are impossible because $\operatorname{Re}(e^{-i\phi}X)$ varies strictly monotonically along each oriented component by the Cauchy--Riemann equations. Hence there is precisely one arc. Removing the cutoffs gives
\begin{equation}
 X(\Gamma_1(t))=tX_*,\quad 0<t<1,\qquad
 \theta_0=\phi=36.33419^\circ,\quad
 \theta_\infty=(\pi-\phi)/4=35.91645^\circ .
\end{equation}
The truncated domain is simply connected. After joining the ends by the cutoff arcs, $\Gamma_1$ can therefore be deformed to the positive real contour with its upper detour. The intermediate curves need not be anti-Stokes lines. The endpoint arc contributions vanish in the limit.

For $\Gamma_2$ use $v=1/u$ and $S$ in Eq.~\eqref{vchart}. We must continue the root with initial argument $\phi/4$.
In the sector $0<|v|<1$, $0<\arg v<\pi/16$, put $P=\operatorname{Im}(e^{-i\phi}S)$. The real edge has $P<0$. On the upper ray the radial derivative has phase
\[
 \pi/4-\tfrac12\arg(1-r^4 e^{i\pi/4})-\tfrac12\arg(1-r^6e^{3i\pi/8}),
\]
between $\pi/4$ and $3\pi/4$. Hence $P>0$ there. Along $v=e^{i\theta}$ one has
\[
 \frac{dS}{d\theta}=-\frac{e^{3i\theta/2}}{2\sqrt{\sin(2\theta)\sin(3\theta)}}.
\]
The derivative of $P$ has the sign of $\sin(\phi-3\theta/2)$. It can change sign only from positive to negative. The logarithm at $v=1$ gives $P\to-\infty$ as $\theta\to0^+$, whereas $P$ is positive at $\pi/16$. There is exactly one crossing. A small excision at $v=1$ is strictly negative. The origin arc also has one crossing by $S\sim v^4/4$. Since $S'$ has no interior zeros, the same regular-level argument joins them. Along this arc $S=(t-1)X_*$ with $t$ increasing from unity.

At the crossing $w=-\log v$ obeys $|w|<\pi/16$. On the continuation,
\begin{equation}
 \frac{dw}{dt}=-\sqrt{24}X_* w L(w),\qquad
 L=e^{3w/2}\sqrt{\frac{\sinh 2w}{2w}\frac{\sinh 3w}{3w}},\quad L(0)=1 .
\end{equation}
On the closed disk of radius $a=\pi/16$, each $\sinh(jw)/(jw)$ differs from unity by at most $\sinh(ja)/(ja)-1<0.06$ for $j=2,3$. Thus $|\arg L|\le 3a/2+\arcsin(0.06)<0.36$. Since $\phi<\pi/4$, $\operatorname{Re}(X_* L)$ has a strictly positive lower bound. It follows that
\[
 \frac{d\log |w|}{dt}=-\sqrt{24}\operatorname{Re}(X_*L)<-c<0 .
\]
The disk traps the ray. It spirals to $u=1$ with $w\sim C e^{-\sqrt{24}X_*t}$. The only singularity in this disk is the horizon of the wave equation.

In $u$, the outgoing arc before entry lies below the real axis at $|u|>1$, $-\pi/16<\arg u<0$. The large connecting arc stays between this sector and the incoming sector. The joined path can be contracted to the real exterior with a horizon detour and a retraced interior segment. All extra windings are local to $u=1$. A pure Frobenius solution acquires only a nonzero scalar under such windings. Consequently the zero set being studied is that of the physical exterior problem.

\lead{Uniform matching in the frequency strip.} Here $N=\operatorname{Re} {\mathcal Z}$, $|\operatorname{Im} {\mathcal Z}|\le M_0$, and $z$ denotes the local wave variable on the horizon side.
Use the matching point $X=X_*/2$. Keep the two straight optical legs except for a lower bypass $|s/X_*|=1/N$ and the remote horizon tail. For the latter, after entry into the trapping disk at a fixed positive time, continue from $s_0$ along $s=s_0+q/\omega$, $q\ge0$. The disk argument still holds since $\arg(1/\omega)=\phi+O_{M_0}(N^{-1})$. This tilt keeps $\operatorname{Im}(\omega s)$ bounded even on the infinite leg. It is an allowed continuation of the same horizon solution. There $V=O(|w|)$ decays exponentially in $q/|\omega|$, and $\psi_{\rm in}/e^{i\omega s}\to1$ selects the pure ingoing Frobenius wave.

\textit{Horizon to midpoint.} Set $z=\omega s$, $\nu=3/8$ and
\[
 F(z)=e^{i\pi(\nu+1/2)/2}\sqrt{\pi z/2}\,H_\nu^{(1)}(z),\qquad
 R(s)=V+\frac{7}{64s^2}.
\]
From $S=v^4/4+v^8/8+O(v^{10})$ we have $R=O(1/s)$ at the bypass. The exact equation differs from the Bessel reference equation by $R/\omega^2$ in $z$. Along the entire horizon-to-midpoint contour,
\begin{equation}
 \int |R/\omega^2|\,|dz|
 \le \frac{C_{M_0}}{|\omega|}\left(1+\int_{1/N}^1\frac{dr}{r}\right).
\end{equation}
The infinite tail contributes a finite $s$-integral since both the exponential and $s^{-2}$ are integrable. The two scaled Hankel columns and their $z$ derivatives are bounded, as is the inverse fundamental matrix. Indeed $|z|\gtrsim1$, the imaginary parts are bounded and the lower continuation to the negative ray has constant connection coefficients. Variation of constants from infinity bounds the coefficient error by $\exp(C_{M_0}\int|R/\omega^2|\,|dz|)-1$. Continuing $F$ through the lower half-plane then gives at the midpoint
\[
 \psi_{\rm in}=e^{iz}+\mathcal B e^{-iz}+O_{M_0}(\log N/N),\qquad \mathcal B=-2i\cos(\pi\nu),
\]
with the same accuracy for the differentiated expression in $z$.

\textit{Boundary to midpoint.} In $x=\omega X$, the reference solution is $\sqrt{\pi x/2}\,J_1(x)$. The remainder $V-3/(4X^2)=O(X^2)$ is bounded on this half. Up to $|x|=1$ its scaled size is $O(|x|^2/N^4)$. The regular and irregular columns behave as $x^{3/2}$ and $x^{-1/2}$, so even the squared irregular column times the perturbation is integrable. Beyond unity the columns are bounded and the integrated perturbation is $O_{M_0}(1/N)$. Hence $\psi_{\rm bdy}=\cos(x-3\pi/4)+O_{M_0}(1/N)$, also for the scaled derivative. Substitution gives Eq.~\eqref{stripdet}.

Although the contour used to estimate the solution depends on $N$, the Wronskian is defined by the original Frobenius data. At fixed sheet these are analytic in a neighbourhood of the strip at sufficiently large $N$. The possible resonances of the horizon indices lie on the imaginary frequency axis. Thus the contour estimate is applicable to the analytic determinant used in section~\ref{stripsec}.

Strictly, the derivatives of a spectral determinant need not be controlled by an estimate at zero momentum. We therefore estimate the insertions separately.
On the horizon side the perturbations in the coefficient equation have integrated magnitudes
\[
 \frac1{|\omega|}\int |g|\,|ds|=O(N^{-1/2}),\qquad
 \frac1{|\omega|}\int |f|\,|ds|=O(\log N/N)
\]
by $g\sim-1/(8s^{3/2})$ and $f\sim-1/(4s)$. The boundary half contributes $O(1/N)$ to either derivative. Differentiating the integral equation once, replacing exact columns by Bessel columns costs at most the corresponding integral norm times $O_{M_0}(\log N/N)$. The frequency derivative of the error in Eq.~\eqref{stripdet} obeys the same bound as the error by Cauchy's estimate on a slightly wider strip.

For the leading coefficients use the Wronskian variation of the reflected-to-incident ratio $\mathcal B/A_{\rm in}$, with $A_{\rm in}=1$ at leading order. For an addition $\epsilon p(z)$ to the squared wave number, $(W_z(F,\partial_\epsilon F))'=-pF^2$. Integrating from the positive end yields $\partial_\epsilon\log(\mathcal B/A_{\rm in})=-\int p F^2 dz/(2i\mathcal B)$ with the integral oriented left to right. The Wronskian identity uses the unperturbed wave with unit coefficient on the positive ray. Differentiating the pole condition gives $2iX_*D_i=-\partial_{k_i^2}\log(\mathcal B/A_{\rm in})$ at leading order, with the regular outer terms contributing at order $1/n$. We obtain
\[
 D_\parallel=-\frac{{\cal I}}{32 \mathcal B X_*\sqrt{\omega_n}}+O(n^{-1}),\qquad
 D_\perp=\frac{\log n}{8 X_*\omega_n}+O(n^{-1}),\qquad
 {\cal I}=\int_{\cal C} z^{-3/2}F^2\,dz .
\]
Here $\mathcal C$ bypasses zero below with fixed radius. The remainder $g+1/(8s^{3/2})=O(s^{-1/2})$ near zero is integrable, as is $f+1/(4s)$ there. The parallel tail beyond $|z|\sim N$ costs $O(N^{-1/2})$ in the integral. The perpendicular insertion has $p=1/z$ with strength $k_\perp^2/(4\omega)$. Only the cross term $2\mathcal B$ on the negative leg yields $-2\mathcal B\log N$ in the integral. The oscillatory pieces are bounded by integration by parts. These estimates concern the leading terms only.

\lead{Finite terms in the dispersion laws.} We evaluate the contour integral of section~\ref{D7} on the same sheet.
For the negative half-line put $t=e^{-i\pi}x$. Each $J_a$ contributes $e^{-i\pi a}$, while the combined weight $t^{-1/2}$ contributes $i$. Orienting the path from negative to positive real $t$ therefore gives the factor $1+i e^{-i\pi(a+b)}$. The two legs are regulated at equal $|t|$ with the lower semicircle retained until the sum is formed.

The contour runs from negative to positive real $t$ below zero. For reproducibility, set $c_{-\nu}=1$, $c_\nu=-e^{-i\pi\nu}$. Expanding in $J_{\pm\nu}$ and continuing the Weber--Schafheitlin integral~\cite{DLMF} gives
\begin{align}
 \mathcal I&=-\frac{\pi e^{i\pi(\nu+1/2)}}{2\sin^2(\pi\nu)}
 \sum_{a,b=\pm\nu}c_ac_b(1+i e^{-i\pi(a+b)})\,\mathcal J_{ab},\\
 \mathcal J_{ab}&=\frac{\sqrt\pi\,\Gamma((a+b+1/2)/2)}
 {\sqrt2\,\Gamma((3/2+a-b)/2)\Gamma((3/2+b-a)/2)\Gamma((3/2+a+b)/2)} .
\end{align}
Separate half-lines require a finite part for $a=b=-\nu$. The small bypass cancels the divergent endpoint term. This gives $\mathcal I\simeq-10.437021+10.437021i$. Differentiating the phase condition yields $C_\parallel\sqrt n$ in $T_\parallel$.

Put $h(u)=\sqrt{(1+u^2)/(1+u^2+u^4)}$. The finite terms from propagation follow from $f\,\dd X=h\,\dd u$ and $g\,\dd X=\dd u/h$. Subtract $U^2/2$ or $\log U$ at upper cutoff $U$, using $s\sim1/(4U^4)$. This gives
\begin{align}
 I_\parallel&=\int_0^1[h^{-1}+(h^{-1}-1)/u^3]\dd u-1/2,\\
 I_\perp&=\int_0^1[h+(h-1)/u]\dd u-\tfrac14\log4 .
\end{align}

These constants enter the finite terms of Eq.~\eqref{main}. In particular the logarithm of the upper cutoff is converted into a logarithm of frequency by the inner solution.

\section{Gauge sector and mixed response on the defect}\label{pumpextra}
\lead{Gauge truncation.} The equatorial sphere has stationary volume under the slipping deformation, and the flat transverse position of the defect is constant along an isometry. The induced metric thus has no linear variation from either scalar in static gauge. The DBI action has no bilinear mixing of these scalars with the singlet gauge fluctuation. For the D5 term $\int P[C_4]\wedge F$ a potential mixing is, up to a boundary term, $\int P[\iota_{\delta X} F_5]\wedge b$. The AdS piece is a four-form on the four noncompact directions and wedges to zero with external $b$. The sphere piece requires four independent internal tangents, whereas the brane wraps only two. No singlet one-form exists on $S^2$, and the integrated magnetic flux is held fixed. These facts justify the gauge truncation for arbitrary spatial momentum. We use the same local boundary terms in the two experiments.

\lead{Cubic coupling.} For the next two equations let $A=b_{vz}$, $B=b_{vx}$, $C=b_{zx}$, $H=b_{vy}$, $I=b_{zy}$ and $J=b_{xy}$.
Write $S_n=-\sigma\int dv\,dz\,d^2x\,L_n$ for the coefficient of $\epsilon^n$ in the action. The DBI square root for $\bar F+\epsilon b$ gives the boundary term $EC$ at first order and, with $f=f_T-E^2z^4$,

\begin{align}
 L_2&=\tfrac12[-A^2+J^2-2BC-2HI+f(C^2+I^2)],\\
 L_3&=\tfrac12 Ez^4[C(A^2-J^2)-2AIJ+(2B-fC)(C^2+I^2)] .
\end{align}
The terms proportional to $HCI$ cancel in $L_3$. No gauge constraint was used to obtain these expressions. The electric background can be arbitrarily strong within the probe approximation.
A spatially uniform pulse along $x$ is the exact ingoing variation $B=-\delta E(v)$, $C=0$. For the two transverse legs $a=\delta A_y(v,z,x)$ we have $A=0$. Hence the only surviving mixed term gives Eq.~\eqref{mixvertex}.

\lead{Mixed response from the cubic vertex.} We derive the mixed susceptibility directly from the cubic vertex in section~\ref{pumpsec} and compare it with the characteristic solution.
For a stationary bias set $E=E_0$ and take a double Laplace transform in $d=t-v_p$ and $\tau=v_p-t'$ with weight $e^{-pd-r\tau}$, $p,r>0$. These variables distinguish the propagation after and before the perturbation. In this calculation $p$ is a frequency. 
Let $a_s$ be the regular, unit-source transverse wave at $\omega=is$, $s>0$. A pump at the difference frequency converts the incoming mode $r$ to the outgoing mode $p$. Put $X(z)=\int_0^z dz'/f(z')$, $z_h=M^{-1/4}$. Then
\[
 {\cal L}_s a_s=(fa_s')'-2s a_s'-k^2 a_s=0,\qquad
 {\cal L}_p\delta a=2E(z^4a_r')'
\]
per unit electric perturbation, with $\delta a(0)=0$. The adjoint test wave $e^{-2pX}a_p$ has unit boundary value and suppresses the horizon term. Integrating by parts and using $\delta G_R=-\sigma\delta a'(0)$ gives the mixed retarded response to the electric source
\begin{equation}
 \frac{\delta G_R^{yy}(p,r;k)}{\sigma\,\delta E}
 =-2E\int_0^{z_h} dz\, z^4(e^{-2pX}a_p)'a_r' .
\end{equation}
This expression retains arbitrary transverse probe momentum $k\hat x$. The pump is spatially homogeneous. Conversion to a vector-potential insertion requires $\delta E=-\partial_v\delta A_x$ and the corresponding endpoint terms.

At $k=0$ the regular solution is constant. At the next order direct integration gives
\[
 a_r'=-\frac{k^2 e^{2rX}}{f}\int_z^{z_h}e^{-2rX(y)}dy+O(k^4).
\]
For $K=(2/\sigma)\partial_{k^2}G_R^{yy}|_0$, the double Laplace transform of $\mathcal R=\delta K/\delta E$ is therefore
\begin{equation}
 \widetilde{\mathcal R}(p,r)=-8Ep\int_0^{z_h}\frac{z^4 e^{-2(p-r)X(z)}}{f(z)^2}
 \left[\int_z^{z_h}e^{-2rX(y)}dy\right]dz .
\end{equation}

The integrand apart from the prefactor is positive. At the horizon it scales as $(z_h-z)^{pz_h/2-1}$, which is integrable for $p>0$. Hence the sign is opposite to $E_0$ even for $p<r$.

\section{Connection and Euclidean moments at finite density}\label{densityapp}
\lead{Local wave and outer finite parts.} With $s=r-1$ and $u=2qs$, the remaining potential is $z_*^2 V=-3/(16s^2)+1/(16s)+O(1)$. In this variable the singular part takes the Whittaker form
\begin{equation}
 \psi_{uu}+\left[-\tfrac14+\frac{\kappa}{u}
 +\frac{1/4-\nu^2}{u^2}\right]\psi=0,\qquad
 \nu=\tfrac14,\qquad
 \kappa=\frac{bq+\lambda/q}{12}-\frac{1}{32q}.
\end{equation}
This local expansion is used for the linear response at $b=0$ and fixed $\ell$. Holding $b$ finite as $|q|\to\infty$ would instead make $\kappa$ large.

In $1/|q|\ll\delta=1-r\ll1$, the inner decaying wave is $W_{\kappa,\nu}(u)$. The Wronskian of its two continuations is proportional to
$[\Gamma(1/2+\nu-\kappa)\Gamma(1/2-\nu-\kappa)]^{-1}$, obtained by expanding in the two Frobenius powers~\cite{DLMF}. Dividing by the two growing amplitudes introduces $(2q\delta)^{-2\kappa}$, since their opposite phases cancel. The logarithmic derivative in $\kappa$ at zero is therefore
\begin{equation}
 \Psi(1/4)+\Psi(3/4)-2\log(2q\delta)
 =-2[\gamma_E+4\log2+\log(q\delta)] .
\end{equation}
Here $\Psi$ is the digamma function. The common $1/(16s)$ term affects both channels equally at this order. The outer propagation removes the matching scale $\delta$.

The first variation of the round-trip WKB exponent is
$-bq\int^{1-\delta}_0 f\,\dd r-(\lambda/q)\int^{1-\delta}_0 g\,\dd r$.
The second integral uses a finite part at the boundary, subtracting $1/r_{\min}$ as required by matching to the regular asymptotics of the vacuum Bessel solution. Define
\begin{align}
 I_h&=\lim_{\delta\to0}\left[\mathrm{FP}\int_0^{1-\delta}h(r)\,\dd r+\tfrac16\log\delta\right],\\
 I_f&=-1-\tfrac16[\log6+\gamma_E+\Psi(1/6)],\qquad
 I_g=-\tfrac16[\log6+\gamma_E+\Psi(-1/6)] .
\end{align}
To see the subtraction explicitly, write $f=(1-r^6)^{-1}-1$ and put $x=r^6$. The two nonconstant integrands become $x^{a-1}/[6(1-x)]$ with $a=1/6,-1/6$. Splitting off $1/[6(1-x)]$ yields $-\log(6\delta)/6$. The integral of the remainder is $-[\Psi(a)+\gamma_E]/6$ by continuation from $a>0$. At $a=-1/6$ this continuation removes precisely the lower-limit term $1/r_{\min}$. The cutoff logarithm cancels the one from the Whittaker solution.
Put $L_h=-I_h-(\gamma_E+4\log2)/6$. Combining the inner and outer terms gives Eq.~\eqref{jump}.

\lead{Subleading order.} Take the momentum derivative at zero before the large-frequency limit. At fixed $\xi=bq^2$ we have $\mathcal X=q\,\partial_\xi\log J_0|_{\xi=0}$. Both diagnostics in Eq.~\eqref{xy} require the coefficient of $q^{-2}$ in the logarithm of the first reflection.
In the outer region set $W=z_*^2V+\xi f+\lambda g$. The two logarithmic derivatives $S_\pm$ obey $S_\pm'+S_\pm^2=q^2+W$. Subtracting the equations and expanding their half-difference $p=(S_+-S_-)/2$ gives
\begin{equation}
 S_\pm=\pm p-\frac{p'}{2p},\qquad
 p=q+\frac{W}{2q}+\frac{W''-W^2}{8q^3}+\cdots .
\end{equation}
Changing the sign of $q$ interchanges the two formal solutions, so $p$ is odd in $q$. The even term in $S_\pm$ gives a common amplitude $p^{-1/2}$. It cancels in the reflected-to-incident ratio that enters the source-normalized jump. The round-trip exponent $-2\int p\,\dd r$ therefore contains no $q^{-2}$ term. In particular the apparent contribution $-W'/(4q^2)$ of a single wave cancels before the momentum derivative is taken.

The endpoints require separate checks. Near $r=0$ the potential is $(\lambda+3/4)/r^2+O(r^4)+\xi O(r^6)$. In the boundary variable $qr$ the first correction to the vacuum Bessel equation is of order $q^{-6}$. After vacuum normalization there is no boundary term at the order in question. Near $s=r-1=0$ we find
\begin{align}
 W&=-\frac{3}{16s^2}-\frac{2a}{s}+c+O(s),\nonumber\\
 a&=\frac{\xi+\lambda}{12}-\frac1{32},\qquad
 c=\frac{59}{64}-\frac{7\xi}{12}+\frac{3\lambda}{4}.
\end{align}
The constant $c$ enters the scaled equation at order $q^{-2}$. Absorb it into $k_c=\sqrt{q^2+c}\sim q$. With $v=2k_cs$ the equation becomes
\[
 \psi_{vv}+\left[-\frac14+\frac{a/k_c}{v}
 +\frac{3}{16v^2}+O(v/q^3)\right]\psi=0 .
\]
The index is unchanged. The Wronskian Jacobian $2k_c$ cancels the product of the two wave normalization factors $(2k_c)^{-1/2}$. Replacing $q$ by $k_c$ changes $a/q$ only at order $q^{-3}$ and its matching logarithm at order $q^{-3}\log q$. The phase shift proportional to $c\delta/q$ matches the regular part of the outer integral.

In the overlap $|q|^{-1}\ll\delta\ll1$ one matches powers of the cutoff before taking the finite part. For example, $q^{-3}\delta^{-2}$ cannot be counted as a new constant at order $q^{-2}$ by setting $\delta=|q|^{-1/2}$. The linear remainder in $s$ first enters at $q^{-3}$ for fixed $v$. Its growing overlap terms match the outer expansion. This leaves the quadratic term of the local connection as the sole contribution at the stated order in the formal single-reflection expansion.

The logarithm of the local connection contains
\[
 \Phi(\kappa)=-\log\Gamma(1/4-\kappa)-\log\Gamma(3/4-\kappa).
\]
The cutoff factor contributes only a term linear in $\kappa$ to the logarithm. By the trigamma reflection identity,
\[
 \Phi''(0)=-\psi_1(1/4)-\psi_1(3/4)=-2\pi^2.
\]
The cross term in $\kappa^2$ gives the momentum correction and $a_1^2-a_0^2$ gives the angular one, as in Eq.~\eqref{subjump}.

\lead{Transfer to large order.} For the Euclidean coefficients the phases $S_m^{-6j}$ agree. Assume a dispersion representation in which the six first jumps dominate to the accuracy of the ratios above. The common leading kernel is $q^{6j-1}e^{-2q}dq$. To quantify the averaging let $\langle\cdot\rangle_j$ denote expectation in this normalized weight. Then
\begin{align}
 \langle q^p\rangle_j&=2^{-p}\frac{\Gamma(6j+p)}{\Gamma(6j)},\qquad
 \langle q^p\log q\rangle_j=\langle q^p\rangle_j[\Psi(6j+p)-\log 2],\\
 \frac{\langle q {\mathcal X}\rangle_j}{j}
 &\simeq 3L_f-\tfrac12[\Psi(6j+1)-\log2],\\
 j\langle {\mathcal Y}/q\rangle_j
 &\simeq\frac{2j}{6j-1}\left(3L_g-\tfrac12[\Psi(6j-1)-\log2]\right).
\end{align}
The last two lines average only the terms displayed in Eq.~\eqref{jump}. They do not include subleading corrections to the common amplitude. Expanding at large $j$ gives
\begin{align}
 x_j&=-\tfrac12\log j+3L_f-\tfrac12\log3+o(1),\\
 y_j&=-\tfrac16\log j+L_g-\tfrac16\log3+o(1).
\end{align}
Common smooth relative amplitude corrections of order $\log q/q$ cancel in the normalized average to this accuracy. Their covariance with the leading observables is suppressed by the relative variance $1/(6j)$ of the kernel. This argument assumes a differentiable asymptotic expansion.

\lead{Local data from the Euclidean expansion.} In the density problem with a flat boundary, the only dimensionful state parameter is $d$ of dimension three. Charge conjugation makes the transverse two-point function even in $d$. Assuming analyticity in the local invariant $dz^3$ therefore gives spacing six. Nonanalytic or additional scales require a different basis. In density units write
\begin{equation}
 z^2 V=\tfrac34+\sum u_j z^{6j},\quad C=1+\sum v_j z^{6j},
 \quad z^2 U=1+\sum h_j z^{6j}.
\end{equation}
The leading terms follow from the vacuum current and the unit sphere. The DBI check $h_j=v_j$ follows from $B=z^{-2}$ and $R=1$. The deformation above gives $h_j=(1-\eta)v_j$ for $j\geq1$.

At order $j$, subtract the response generated by all lower orders, including their iterations, and denote the three residuals by $r_j^{(0)},r_j^{(b)},r_j^{(1)}$ for $c_{0j}(0),\partial_b c_{0j}(0),c_{1j}(0)$. A variation of the unit-source solution satisfies the inhomogeneous vacuum equation with source $\delta V\,\psi_{\rm vac}$. Integrating its Wronskian with $\psi_{\rm vac}=\sqrt t K_{\ell+1}(t)/(2^\ell\Gamma(\ell+1))$ between zero and infinity gives
\begin{align}
 M_\nu(m)&=\int_0^\infty t^{m-1}K_\nu(t)^2\,dt
 =\frac{2^{m-3}\Gamma(m/2)^2\Gamma(m/2+\nu)\Gamma(m/2-\nu)}{\Gamma(m)},\\
 r_j^{(0)}&=u_j M_1(6j),\quad r_j^{(b)}=v_j M_1(6j+2),\quad
 4r_j^{(1)}=(u_j+3h_j)M_2(6j).
\end{align}
Each moment is finite and positive for $m>2\nu$. This proves formal triangular recovery. The $b^2$ term contains no new coefficient at order $j$ for this action and can test its assumed momentum dependence. This statement concerns an asymptotic sequence. Flat terms such as $e^{-Q}$ do not change it.

\par
\small
\begin{thebibliography}{99}\interlinepenalty=10000\setlength{\itemsep}{1pt}
\bibitem{maldacena} J. M. Maldacena, \emph{The Large $N$ Limit of Superconformal Field Theories and Supergravity}, \arx{hep-th/9711200}.
\bibitem{gkp} S. S. Gubser, I. R. Klebanov and A. M. Polyakov, \emph{Gauge Theory Correlators from Non-Critical String Theory}, \arx{hep-th/9802109}.
\bibitem{witten} E. Witten, \emph{Anti De Sitter Space and Holography}, \arx{hep-th/9802150}.
\bibitem{r15} L. Fidkowski, V. E. Hubeny, M. Kleban and S. Shenker, \emph{The Black Hole Singularity in AdS/CFT}, \arx{hep-th/0306170}.
\bibitem{ope} N. \v{C}eplak, H. Liu, A. Parnachev and S. Valach, \emph{Black Hole Singularity from OPE}, \arx{2404.17286}.
\bibitem{r16} H. F. Jia and M. Rangamani, \emph{Thermal spectral function asymptotics and black hole singularity in holography}, \arx{2512.15114}.
\bibitem{r17} H. F. Jia and M. Rangamani, \emph{Exact holographic thermal spectral functions: OPE, non-perturbative corrections, and black hole singularity}, \arx{2604.10803}.
\bibitem{r18} H. F. Jia and M. Rangamani, \emph{Expiscating the black hole singularity in holography}, \arx{2611.13261}.
\bibitem{line} S. Giombi, Y.-Z. Li and J. Shan, \emph{Bouncing singularities and thermal correlators on line defects}, \arx{2603.11012}.
\bibitem{hear} S. A. Hartnoll and A. Zhiboedov, \emph{Can one hear the shape of a black hole singularity?}, JHEP 12 (2026) 003, \arx{2609.07514}.
\bibitem{veil} S. A. Hartnoll and A. Zhiboedov, \emph{A veiled BKL singularity and its holographic probes}, \arx{2611.41791}.
\bibitem{kk} A. Karch and E. Katz, \emph{Adding flavor to AdS/CFT}, \arx{hep-th/0205236}.
\bibitem{defect} O. DeWolfe, D. Z. Freedman and H. Ooguri, \emph{Holography and defect conformal field theories}, \arx{hep-th/0111135}.
\bibitem{ko} A. Karch and A. O'Bannon, \emph{Holographic thermodynamics at finite baryon density: Some exact results}, \arx{0709.0570}.
\bibitem{osm} K.-Y. Kim, J. P. Shock and J. Tarr\'io, \emph{The open string membrane paradigm with external electromagnetic fields}, \arx{1103.4581}.
\bibitem{BKK} A. Banerjee, A. Kundu and S. Kundu, \emph{Emergent horizons and causal structures in holography}, \arx{1605.07368}.
\bibitem{AF} M. Ali-Akbari and K. Bitaghsir Fadafan, \emph{Conductivity at finite 't Hooft coupling from AdS/CFT}, \arx{1008.2430}.
\bibitem{WSM} K. Bitaghsir Fadafan, A. O'Bannon, R. Rodgers and M. Russell, \emph{A Weyl Semimetal from AdS/CFT with Flavour}, JHEP 04 (2021) 162, \arx{2012.11434}.
\bibitem{GBWSM} F. Mousavi and K. Bitaghsir Fadafan, \emph{A Holographic Weyl Semimetal in an Effective Gauss--Bonnet Geometry}, \arx{2611.05182}.
\bibitem{FRE} K. Bitaghsir Fadafan, J. Cruz Rojas and N. Evans, \emph{Deconfined, Massive Quark Phase at High Density and Compact Stars: A Holographic Study}, Phys. Rev. D 101 (2020) 126005, \arx{1911.12705}.
\bibitem{r9} A. Karch and S. L. Sondhi, \emph{Non-linear, Finite Frequency Quantum Critical Transport from AdS/CFT}, \arx{1008.4134}.
\bibitem{r10} J. Sonner and A. G. Green, \emph{Hawking Radiation and Non-equilibrium Quantum Critical Current Noise}, \arx{1203.4908}.
\bibitem{r11} S. Nakamura and H. Ooguri, \emph{Out of Equilibrium Temperature from Holography}, \arx{1309.4089}.
\bibitem{meson} M. Kruczenski et al., \emph{Meson spectroscopy in AdS/CFT with flavour}, \arx{hep-th/0304032}.
\bibitem{fan} B.-W. Fan and R.-Q. Yang, \emph{Inverse problem of correlation functions in holography}, \arx{2310.10419}.
\bibitem{ac} G. Grignani, A. Marini, L. Papini and A.-C. Pigna, \emph{AC conductivities of a holographic Dirac semimetal}, JHEP 12 (2018) 109, \arx{1807.10717}.
\bibitem{chaos} A. Banerjee, A. Kundu and R. Poojary, \emph{Maximal Chaos from Strings, Branes and Schwarzian Action}, \arx{1811.04977}.
\bibitem{flux} G. Grignani, N. Kim and G. W. Semenoff, \emph{D3-D5 Holography with Flux}, \arx{1203.6162}.
\bibitem{sk} F. M. Haehl, R. Loganayagam and M. Rangamani, \emph{Schwinger--Keldysh formalism I: BRST symmetries and superspace}, \arx{1610.01940}.
\bibitem{HO} K. Hashimoto and T. Oka, \emph{Vacuum instability in electric fields via AdS/CFT: Euler--Heisenberg Lagrangian and Planckian thermalization}, \arx{1307.7423}.
\bibitem{HN} H. Hoshino and S. Nakamura, \emph{Effective temperature of non-equilibrium dense matter in holography}, \arx{1412.1319}.
\bibitem{inst} S. Ishigaki, S. Kinoshita and M. Matsumoto, \emph{Dynamical stability and filamentary instability in holographic conductors}, \arx{2112.11677}.
\bibitem{IKM} S. Ishigaki, S. Kinoshita and M. Matsumoto, \emph{Stark effect and dissociation of mesons in holographic conductor}, \arx{2308.00361}.
\bibitem{ammon} M. Ammon et al., \emph{On stability and transport of cold holographic matter}, \arx{1108.1798}.

\bibitem{DLMF} NIST Digital Library of Mathematical Functions, \href{https://dlmf.nist.gov/13.14}{Sec.~13.14}, \href{https://dlmf.nist.gov/13.19}{Sec.~13.19} and \href{https://dlmf.nist.gov/10.22}{Sec.~10.22}.
\end{thebibliography}
\end{document}